\documentclass[twocolumn,letterpaper]{IEEEAerospaceCLS}

\usepackage{graphicx}
\usepackage{amsmath}
\usepackage{booktabs}
\usepackage{array}
\usepackage{multirow}
\usepackage{xcolor}
\usepackage{soul}
\usepackage{enumitem}
\usepackage{cuted}    
\usepackage{capt-of}  

\usepackage{algorithm}
\usepackage{algpseudocode}
\algrenewcommand{\algorithmicrequire}{\textbf{Input:}}
\algrenewcommand{\algorithmicensure}{\textbf{Output:}}
\algrenewcommand{\algorithmiccomment}[1]{{\itshape\ $\triangleright$~#1}}
\usepackage[colorlinks=true, urlcolor=blue, linkcolor=black, citecolor=black]{hyperref}
\usepackage{nameref}
\DeclareRobustCommand{\ssec}[1]{\emph{\nameref{#1}}}
\graphicspath{{figures/}}

\newcolumntype{R}{>{\raggedleft\arraybackslash}p{0.9cm}}
\renewcommand{\arraystretch}{1.35}
\newcommand{\hd}[1]{\textbf{#1}}          
\newcommand{\tnote}[1]{\par\smallskip{\scriptsize #1}}

\begin{document}

\title{Mission and Feasibility Study of Space-Based Surveillance using MOST: Multi-Observer Star-trackers}




\author{%
Sithija Ranaraja\\
National University of Singapore\\
5 Sports Drive, Singapore 117292\\
sithija.ranaraja@u.nus.edu
\and
Sean Keyuan Yeo\\
National University of Singapore\\
5 Sports Drive, Singapore 117292\\
yksean89@nus.edu.sg
\and
Ankit Srivastava\\
National University of Singapore\\
5 Sports Drive, Singapore 117292\\
eleanki@nus.edu.sg
\and
Shu Ting Goh\\
National University of Singapore\\
Singapore 117583\\
shuting@nus.edu.sg
\and
Bharadwaj Veeravalli\\
National University of Singapore\\
Singapore 117583\\
elebv@nus.edu.sg
\and
Sheral Crescent Tissera\\
National University of Singapore\\
5 Sports Drive, Singapore 117292\\
tsheral@nus.edu.sg
\thanks{\footnotesize 979-8-3195-1048-8/27/$\$31.00$ \copyright2027 IEEE. Personal use of this material is permitted.  Permission from IEEE must be obtained for all other uses, in any current or future media, including reprinting/republishing this material for advertising or promotional purposes, creating new collective works, for resale or redistribution to servers or lists, or reuse of any copyrighted component of this work in other works.}
}

\maketitle

\thispagestyle{plain}
\pagestyle{plain}

\begin{abstract}\textbf{Space-based surveillance enables persistent, wide-area monitoring of space objects, unaffected by weather, atmospheric effects, and ground-based viewing constraints. Using sensors already on operational spacecraft, such as dual-purpose multi-head star trackers, space-based surveillance systems (SBSS) can support resident space object (RSO) catalog maintenance. Motivated by Singapore’s near-equatorial orbits (NEqOs) and the widespread use of sun-synchronous orbits (SSOs) for Earth observation, we evaluate a mixed NEqO/SSO SBSS architecture through image-level simulations using the orbits of 10,592 Starlink satellites as representative RSO trajectories. The RSOs are initially modeled as 3\,m-diameter spheres to approximate the
Starlink main-body size. The same orbital information is subsequently used
to simulate RSO sizes down to 1\,cm, enabling a consistent comparison of
SBSS detection performance across target sizes. With no known commercial or open-source equivalent, we develop the Multi-Observer Star-Tracker (MOST) simulation framework, modeling RSO brightness with mixed diffuse--specular reflectance and using a single pipeline for concurrent attitude determination and RSO tracking. We analyze geometric, photometric, and detection metrics to quantify mission performance and sensor requirements. Our analysis shows that a 16-satellite constellation in SSO, NEqO, or a combination of both achieves $\approx$89\% catalog coverage within 24 h, saturating at the geometric ceiling. This coverage is achievable for 3 m, 10 cm, and 5 cm RSOs with limiting magnitudes ($V$) of at least 5.5, 13, and 14.5, respectively. Thus, a 16-satellite constellation equipped with typical dual-purpose star trackers of end-of-life $V=6$ enables 24-h cataloging coverage of 99\% of geometrically observable RSOs $\geq$ 3 m. We also detail the trade-off between observer count and surveillance performance, orbital-plane effects on RSO detectability, and operational feasibility, including the potential value of SBSS-derived state updates.}

\end{abstract}

\vspace{-4.0em}

\tableofcontents

\section{Introduction}

\begin{figure}[!b]
\centering
\includegraphics[width=\columnwidth]{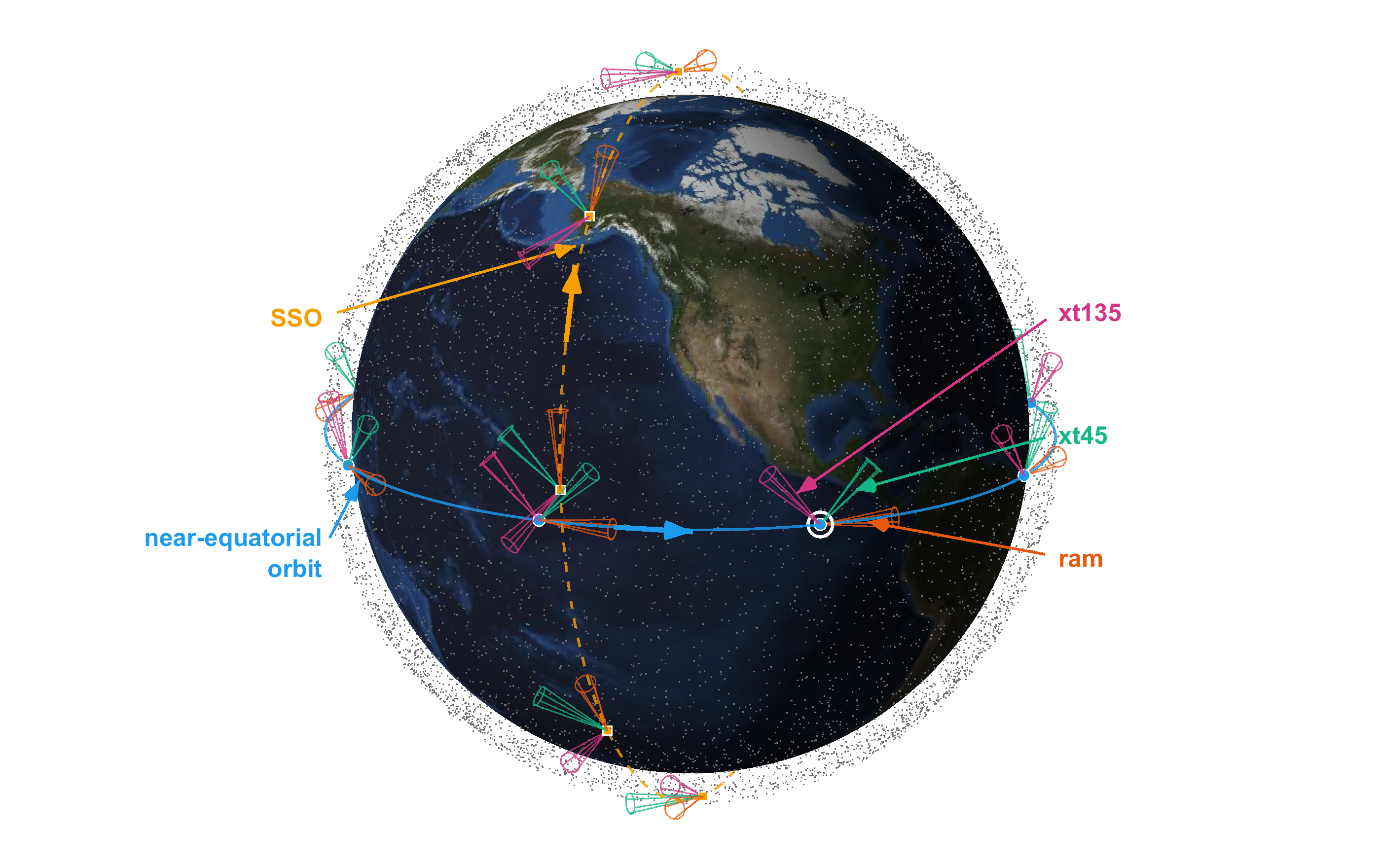}
\caption{Sixteen-satellite constellation adopted as the operating point, with eight near-equatorial and eight SSO observers near 500\,km, each carrying three horizontally pointed
star-tracker cameras. Gray points show the RSO catalog, and the globe is illuminated at the simulated epoch.}
\label{fig:scene16}
\end{figure}

The population of resident space objects (RSOs) in low Earth orbit (LEO) has
grown sharply with the deployment of large commercial constellations. SpaceX
alone had 10{,}987 Starlink spacecraft in orbit as of August
2026~\cite{mcdowell2026starlink}. As the population grows, so does the number
of potential conjunctions, and each collision can generate debris that
worsens the long-term environment through the self-sustaining cascade
described by Kessler~\cite{kessler1978collision}. Avoiding such collisions depends on accurate and frequently updated orbital information, so
that conjunctions are identified with enough confidence and lead time to
act~\cite{maskell2008sapphire}. Consequently, reliable RSO catalog maintenance requires repeated observations.

Today, space surveillance obtains these repeated measurements primarily from
ground-based radar and optical sensors. Ground-based optical observations are further constrained by illumination, weather, and atmospheric conditions, and the few available sensors must be tasked toward selected objects~\cite{maskell2008sapphire,chowdhury2025tasking,oakes2022ddqn}.
In contrast, space-based optical sensing removes these atmospheric and fixed-site
constraints and provides observation geometries unavailable from the ground.
Its operational value was demonstrated by the Space-Based Visible (SBV)
sensor on the Midcourse Space Experiment (MSX), which became an operational
Space Surveillance Network sensor and improved the quality of the deep-space
catalog~\cite{stokes1998sbv,sharma2002operational}.

Star trackers already carried by operational spacecraft offer an
opportunistic alternative to dedicated surveillance payloads such as SBV. A modern commercial off-the-shelf (COTS) star tracker is a small-aperture,
wide-field imager with an onboard star catalog and centroiding pipeline.
In addition to cataloged stars, its images may contain sunlit RSOs appearing
as unresolved point sources or trails against the stellar background. Once
separated from the stellar detections, these non-stellar sources can provide
angular measurements of RSOs without requiring a dedicated surveillance
sensor, while preserving the star tracker's primary attitude-determination
function. Flight-qualified star-tracker systems can employ multiple optical heads to
improve operational availability and provide greater flexibility in the
presence of viewing constraints. For example, Sodern's Hydra Access supports
up to three optical heads~\cite{sodernHydra}, motivating the three-head
architecture adopted in this study.

Prior work on dual-purpose star trackers can be grouped into sensor-level and
constellation-level studies. At the sensor level, RSO detection has been demonstrated using simulated star-tracker imagery~\cite{clemens2018startracker,spiller2020onorbit}, while learned detection
methods have also been investigated~\cite{dave2020ml}. Subsequent studies extended these demonstrations to
real space imagery~\cite{dave2022rsonet}, stratospheric balloon observations~\cite{dualpurpose2024balloon}, and an on-orbit benchmark
~\cite{suthakar2026benchmark}. Collectively, these studies establish the
feasibility of detecting RSOs in star-tracker-class imagery.

At the constellation level, Dave and Lee~\cite{dave2022virtual} evaluated
hosted dual-purpose star trackers using photometric and signal-to-noise models,
while Gong and Hu~\cite{gong2026inorbit} analyzed proliferated LEO optical
sensors using analytical coverage and revisit metrics. These studies
demonstrate the potential of distributed optical sensing but model sensor
performance analytically rather than through image-level simulation.
Consequently, these constellation-level studies do not jointly evaluate
observation geometry, target photometry, and image-processing performance.

Unlike tasked surveillance sensors, fixed star trackers do not actively point
toward individual RSOs. Their observation opportunities are therefore
determined by the relative geometry among the observer orbit, sensor
boresight, and target trajectory. This geometry determines the observation
range, solar phase angle (the Sun--RSO--observer angle), illumination, apparent angular rate, and observation
duration, which in turn affect RSO detectability and re-observation
opportunities. Constellation geometry and sensor sensitivity are therefore
coupled: similar geometric coverage can produce substantially different
detectability, re-observation cadence, and multi-observer viewing
opportunities. This coupling motivates a central mission-level question: how
do constellation geometry and sensor sensitivity jointly determine
surveillance performance for a large LEO population?

We identify four gaps in the existing literature:

\begin{enumerate}[label=\arabic*., leftmargin=*, align=left]

\item \textbf{Image-level multi-observer modeling.}
The combined effects of geometry, photometry, and image processing remain
insufficiently examined at the constellation level~\cite{dave2022virtual,gong2026inorbit,clark2021rsosim}.

\item \textbf{Untasked constellation performance.}
The scaling of coverage, re-observation cadence, and simultaneous detection
with fixed, untasked observers remains largely unexplored~\cite{shtofenmakher2025tasking,shimane2024cislunar}.

\item \textbf{Sensor requirements across target size and orbit.}
The relationship among limiting magnitude, target size, and observer orbital
plane has received limited quantitative assessment for meter- to
centimeter-class RSOs~\cite{shtofenmakher2024phase,shell2010optimizing}.

\item \textbf{Operational utility of SBSS observations.}
The potential contribution of SBSS observations to conjunction assessment and
orbit-knowledge maintenance during ground-tracking outages remains
insufficiently assessed~\cite{ferreira2023oneshot,xie2025angleonly}.

\end{enumerate}

To investigate these gaps, we develop the Multi-Observer Star-Tracker (MOST)
simulation framework and apply it to a mixed near-equatorial/sun-synchronous
SBSS architecture (Figure~\ref{fig:scene16}). MOST performs image-level
simulation of a 10{,}592-object LEO population and jointly evaluates geometric,
photometric, and image-processing effects across meter- to centimeter-class
targets. Representative covariance-propagation studies further examine the
potential operational value of periodic SBSS-derived state updates during
interruptions to ground-based tracking.

Using the MOST simulation framework, we address these gaps through the
following contributions:

    \begin{enumerate}[label=\arabic*., leftmargin=*, align=left]
    
    \item \textbf{The Multi-Observer Star-Tracker (MOST) simulation framework},
    an end-to-end framework that renders star-tracker images for every optical head in the constellation and processes each frame through a single pipeline
    for attitude determination and RSO detection and tracking. MOST achieves a
    median attitude boresight error of 1.22\,arcsec and a median RSO line-of-sight
    residual of 1.94\,arcsec (0.036\,px)
    (Sections~\ref{sec:framework} and~\ref{sec:results}).
    
    \item \textbf{A constellation-level assessment} of coverage, re-observation
    cadence, and simultaneous detection. Coverage saturates at 16 three-head
    observers, while further scaling primarily improves re-observation cadence,
    with 7\,h re-observation increasing from 56.9\% to 98.9\%. Among the configurations studied, the mixed-plane architecture yields the
    largest population of RSOs simultaneously detected by three or more observers,
    creating spatially separated lines of sight that can support triangulation
        (Section~\ref{sec:results}).
        
    \item \textbf{An observability assessment} linking orbital plane, target size,
    and sensor sensitivity. The analysis quantifies the limiting magnitude
    required across object sizes. Near the sensor sensitivity limit, the simulated
    near-equatorial configuration detects 14--23 times more 1--10\,cm objects
    than the simulated SSO configuration because of more favorable range and
    illumination geometry
    (Sections~\ref{sec:results} and~\ref{sec:discussion}).
    
    \item \textbf{An operational feasibility assessment} examining the potential
    value of periodic SBSS-derived state updates during interruptions to
    ground-based tracking. Representative covariance-propagation studies quantify
    their effect on orbit-knowledge degradation and conjunction-assessment
    uncertainty (Section~\ref{sec:discussion}).
    
    \end{enumerate}

Through these contributions, we demonstrate that a 16-satellite constellation
of dual-purpose star trackers can observe nearly every geometrically observable
Starlink-class RSO within 24\,h, addressing the timely challenge of cataloging
a rapidly growing LEO population.

\raggedbottom

The remainder of this paper is structured as follows.
Section~\ref{sec:related} reviews space-based optical surveillance missions,
surveillance constellation design, star trackers as opportunistic
surveillance sensors, and photometric modeling. Section~\ref{sec:framework} presents the simulation
framework, including the photometric and sensor models, the dual-purpose
detection pipeline, and the simulation scenario. Section~\ref{sec:results} reports measurement accuracy, coverage, cadence, simultaneous detection, detectability, and observing geometry. Section~\ref{sec:discussion} maps these results onto flight-available sensors,
assesses the operational value of the observations, consolidates the
findings, and states the limitations of the study.
Finally, Section~\ref{sec:conclusions} concludes the paper.

\section{Background and Related Work}
\label{sec:related}

The concept of using star trackers for space surveillance lies at the
intersection of space-based optical sensing, surveillance constellation
design, and opportunistic RSO detection. This section examines prior work in
these areas and the photometric basis required to evaluate such an
architecture.

\subsection{Space-Based Optical Surveillance Missions}
\label{sec:flown}

Space-based optical surveillance has been demonstrated with dedicated sensors
designed for RSO detection and tracking. The Space-Based Visible (SBV) sensor
on the Midcourse Space Experiment (MSX), launched in 1996 into an 898\,km
near-sun-synchronous orbit~\cite{stokes1998sbv}, used $420\times420$ pixel
charge-coupled-device imagers with a 15\,cm aperture telescope. Earth-limb
observations were supported by extensive baffling, and onboard processing
detected non-stellar moving objects~\cite{harrison1996sbvsensor}. SBV
demonstrated sensitivity equivalent to a 22\,cm specular sphere with
reflectivity 0.8 at 3{,}000\,km~\cite{stokes1998sbv}. Canada's Sapphire similarly uses a dedicated optical payload for surveillance
of objects in orbits between 6{,}000 and 40{,}000\,km~\cite{maskell2008sapphire}. NEOSSat provides a further example of
space-based optical RSO observation, using a dedicated
Maksutov--Cassegrain telescope to track satellites and debris in medium and
geosynchronous Earth orbits~\cite{csa2014neossat}.

These missions demonstrate the capability of dedicated space-based optical
sensors for RSO surveillance. Their architectures, however, differ
fundamentally from the opportunistic sensing considered here. SBV, for
example, combines a dedicated aperture several times larger than that of a
star tracker with deliberate pointing, baffling, and 0.4--1.6\,s
integrations~\cite{harrison1996sbvsensor}. This study instead considers
distributed, untasked, wide-field star trackers whose primary function
remains attitude determination.

\subsection{Constellation Design for Space Surveillance}

Space-surveillance constellation design has commonly been formulated as an
optimization and sensor-tasking problem. Prior studies have considered
graph-based constellation design~\cite{owens2025graph} and optimization
frameworks that couple constellation design with sensor scheduling and
pointing~\cite{shimane2024cislunar,shtofenmakher2025tasking}. Related
ground-based sensor-tasking studies employ stochastic geometry~\cite{chowdhury2025tasking} and reinforcement learning~\cite{oakes2022ddqn}, while resilient coverage control has been investigated
for LEO constellations more generally~\cite{zhao2022resilient}.

For purpose-built space-surveillance constellations,
Shtofenmakher and Balakrishnan~\cite{shtofenmakher2025tasking}
incorporate apparent visual magnitude ($V$),
an inverse logarithmic measure of observed brightness,
and solar phase angle into sensor tasking. Using 24 agile, body-pointed
spacecraft, they report up to 99.6\% coverage over 24\,h for catalogs of up
to 20{,}000 objects. In contrast, the architecture considered here uses
fixed, untasked sensors.

A tasked sensor can direct its line of sight toward a selected RSO, whereas
a fixed star tracker observes an object only when it crosses the field of
view imposed by the host spacecraft attitude. For an untasked architecture,
constellation geometry therefore determines both whether an observation
occurs and the conditions under which it occurs. Geometric coverage alone is
consequently insufficient to characterize surveillance performance.

\subsection{Star Trackers as Opportunistic Surveillance Sensors}

Image-level studies have demonstrated that star-tracker-class sensors can
provide RSO measurements in addition to their primary attitude-determination
function. Clemens et al.~\cite{clemens2018startracker} evaluated commercial
star trackers for RSO detection using simulated imagery, while Spiller et
al.~\cite{spiller2020onorbit} developed an onboard RSO extraction method for
simulated star-tracker observations. Learned detection methods have also been
investigated for the low-resolution, short-exposure regime characteristic of
these sensors~\cite{dave2020ml}. Subsequent work extended these demonstrations
to real space imagery with RSOnet~\cite{dave2022rsonet}, joint attitude
determination and RSO detection in a stratospheric balloon experiment~\cite{dualpurpose2024balloon}, and an on-orbit benchmark containing
1{,}378 star-tracker-class frames with 4{,}237 verified RSO instances for
detection, tracking, and attitude-estimation validation~\cite{suthakar2026benchmark}.

Detectability studies further identify the conditions under which these
measurements are available. Shtofenmakher and
Balakrishnan~\cite{shtofenmakher2024phase} quantify the effects of phase
angle, sensor properties, and streak speed on debris detection with
frame-based commercial star trackers. These factors link sensor-level
detectability to the observing geometry produced by a surveillance
constellation.

Constellation-level studies address this broader geometry using analytical
sensor representations. Dave and Lee~\cite{dave2022virtual} evaluate a
virtual constellation of hosted, small-aperture, wide-FOV dual-purpose star
trackers in stare mode using photometric and signal-to-noise models. Gong and
Hu~\cite{gong2026inorbit} develop an analytical framework for the coverage and
revisit performance of proliferated LEO optical sensors. These studies extend
the analysis from individual sensors to distributed surveillance, while the
purpose-built architecture of Shtofenmakher and
Balakrishnan~\cite{shtofenmakher2025tasking} represents the complementary
tasked, body-pointed case.

Together, these studies provide image-level evidence for opportunistic RSO
detection and analytical methods for constellation-level surveillance
analysis. This body of work establishes the sensor and mission-analysis basis
for the multi-observer framework developed in
Section~\ref{sec:framework}.

\subsection{Photometric Modeling}

Optical RSO detectability depends on the apparent brightness produced by the
observation geometry and target properties. A common baseline models an RSO
as a Lambertian sphere of specified albedo, with apparent visual magnitude determined
by reflected solar flux, slant range, and solar phase angle~\cite{hostetler2019phase}. Spherical models can additionally represent
diffuse and specular reflection through a mixing coefficient
$\beta$~\cite{shell2010optimizing,hejduk2011specular}. More detailed,
geometry-resolved models can incorporate three-dimensional target geometry
and surface properties~\cite{allworth2020lightcurve}. This study adopts the
analytical mixed diffuse--specular spherical formulation described in
Section~\ref{sec:framework}, which has also been applied to RSO image
simulation~\cite{clark2021rsosim}. 

Sensor sensitivity then determines which geometrically visible objects are
detectable. Star trackers are designed primarily for attitude determination,
and their small apertures and short exposures constrain their limiting apparent visual
magnitude for RSO detection. Reported limits for dual-purpose star trackers
range from approximately $V=5.8$~\cite{castanheira2026dualpurpose} to
$V=9$~\cite{denver2019debris}. Accordingly, this study adopts $V=6$ as a conservative analysis threshold
near the lower end of the reported range. For each simulated encounter, the apparent visual magnitude of the RSO is
evaluated from target size and albedo together with slant range and solar
phase angle.

\section{Simulation Framework}
\label{sec:framework}
For a given epoch, constellation, and RSO catalog, the MOST framework renders a
star-tracker frame for every optical head at each time step, with RSO
brightness modeled using the diffuse--specular reflectance formulation
described in \ssec{sec:photometric}. A single detection pipeline (SDP; Algorithm~\ref{alg:pipeline}) processes each frame for both attitude
determination and RSO tracking. The framework is implemented in MATLAB, and
the Appendix lists the inputs required to reproduce the simulation runs.

\subsection{Orbit propagation and constellation synthesis}
Observers and RSOs are propagated with SGP4~\cite{vallado2006sgp4} from two-line element sets (TLEs). Each observer
ring is initialized from a real TLE, with observers distributed uniformly in
mean anomaly while retaining the seed orbit's orbital plane and altitude. The
80-satellite configuration uses two 40-satellite rings with observers spaced
$9^\circ$ in mean anomaly, corresponding to approximately 1{,}080\,km along
track. The near-equatorial ring is initialized from the LUMELITE-4 orbit
(497--502\,km, $10^\circ$ inclination), while the sun-synchronous ring uses
a Transporter-16 rideshare orbit ($\sim$508\,km, $97.4^\circ$ inclination).

\subsection{RSO photometric model}
\label{sec:photometric}
Each RSO is modeled as a sphere of diameter $d$ and albedo $\rho$, with
cross-sectional area $A=\pi(d/2)^2$. Solar arrays are excluded from the
optical model because of their comparatively low reflectance. RSOs within
Earth's cylindrical umbra receive no direct solar illumination and are
therefore excluded before brightness is evaluated. RSO brightness is modeled
using the mixed diffuse--specular spherical formulation of
Hejduk~\cite{hejduk2011specular} and \v{S}ilha et
al.~\cite{silha2023phase}, following its application to RSO image simulation
by Clark et al.~\cite{clark2021rsosim}. For a solar phase angle $\alpha$, the diffuse and specular phase terms that
describe how reflected brightness varies with viewing geometry are,
\begin{equation}
F_\mathrm{diff}(\alpha) = \frac{2}{3\pi^2}\Big[(\pi-\alpha)\cos\alpha + \sin\alpha\Big],
\quad
F_\mathrm{spec} = \frac{1}{4\pi},
\label{eq:phase}
\end{equation}
These phase terms are combined with the object area and albedo to obtain the
effective reflecting cross-section,
\begin{equation}
\rho_{AF} = \rho A \big(B_\mathrm{diff} F_\mathrm{diff} + B_\mathrm{spec} F_\mathrm{spec}\big).
\end{equation}
Here, $B_\mathrm{diff}=\beta$ and $B_\mathrm{spec}=1-\beta$, such that
$\beta$ controls the relative contributions of diffuse and specular
reflection.

The mixed model retains both reflection components across the range of phase
angles encountered in the simulation. At large solar phase angles, the diffuse
phase term approaches zero, while the phase-independent specular term remains
nonzero. 

A common albedo of $\rho=0.17$ is adopted for
all RSOs as a conservative reference for the
simulation, considering the nominal debris
albedo of 0.175 reported by Mulrooney et
al.~\cite{mulrooney2008albedo} and the spacecraft
albedo of 0.20 assumed
in~\cite{shtofenmakher2025tasking}. Both values
are based on purely diffuse (Lambertian)
reflection, motivating a predominantly diffuse
photometric model. Following Hejduk's
diffuse--specular
formulation~\cite{hejduk2011specular}, a mixing
coefficient of $\beta=0.90$ is selected,
consistent with the highly diffuse range
($\beta=0.9$--$1.0$) observed by \v{S}ilha et
al.~\cite{silha2023phase} in 47.9\% of rocket
upper stages, 31.7\% of debris objects, and
23.2\% of spacecraft. These common parameters
provide a nominal basis for evaluating size-
and range-dependent detectability across RSO
classes, while variations in actual reflectance
properties are addressed in
\ssec{sec:limitations}.

 The resulting reflecting cross-section is then converted to apparent visual
magnitude using the Sun--object ($d_\odot$) and object--sensor ($r$) distances. 
\begin{equation}
V = V_\odot - 2.5\log_{10}\!\frac{\rho_{AF}}{a^2}
      + 5\log_{10}\!\frac{d_\odot r}{a^2},
\label{eq:vmag}
\end{equation}
where $V$ denotes the RSO apparent visual magnitude,
determined by reflected sunlight and viewing geometry,
and $V_\odot=-26.74$ is the apparent visual magnitude
of the Sun at $a=1$\,AU. Lower $V$ indicates greater
brightness and detectability at a fixed sensor limit. The detector signal follows from
the V-band zero-point photon irradiance $E_0$,
\begin{equation}
S_{e^-} = E_0\,10^{-0.4V}\,\eta\,\tau\,A_\mathrm{app}\,t_\mathrm{int},
\label{eq:electrons}
\end{equation}
with quantum efficiency $\eta$, optical transmittance $\tau$, aperture area
$A_\mathrm{app}$, and integration time $t_\mathrm{int}$, following the
star-tracker signal model of Wei et al.~\cite{wei2014exposure}.

\subsection{Sensor model}
\begin{figure}[!t]
\centering
\includegraphics[width=\columnwidth]{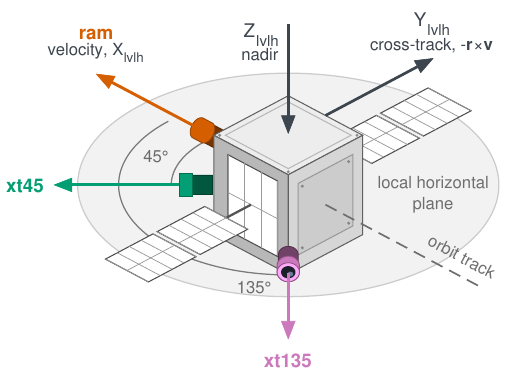}
\caption{Three-head star-tracker configuration in the LVLH frame, with ram, xt45, and xt135 boresights at $0^\circ$, $45^\circ$, and $135^\circ$ in the local horizontal plane.}
\label{fig:heads}
\end{figure}

The simulated sensor is representative of a CMOS active-pixel sensor in a small-satellite commercial
off-the-shelf (COTS) star-tracker system. It uses a $1024\times1024$
active-pixel array based on the STAR1000 sensor~\cite{star1000}, while the
remaining optical and detector characteristics are selected to represent this
sensor class (Table~\ref{tab:sensor}). Each satellite is equipped with three
optical heads, the maximum number supported by the flight-qualified Hydra
Access system that motivates the proposed architecture, resulting in 240
sensor feeds across the 80-satellite constellation. The optical heads are
mounted in the horizontal plane of the local-vertical local-horizontal (LVLH)
frame to avoid viewing the Earth. They are oriented at $0^\circ$,
$45^\circ$, and $135^\circ$ relative to the ram (along-track) direction, thereby providing
three distinct viewing directions (Figure~\ref{fig:heads}).

\begin{table}[t]
\centering\footnotesize
\setlength{\tabcolsep}{7pt}\renewcommand{\arraystretch}{1.45}
\caption{Modeled COTS star-tracker configuration. Derived quantities follow
from the sensor parameters. The conservative $V=6$ analysis threshold is
distinct from the SDP's $\mathrm{SNR}\geq4$ source-extraction criterion. Hardware sensitivity is assessed in Section~\ref{sec:discussion}.}
\label{tab:sensor}
\setlength{\tabcolsep}{3pt}
\begin{tabular}{|>{\raggedright\arraybackslash}p{0.27\columnwidth}|>{\raggedright\arraybackslash}p{0.20\columnwidth}|>{\raggedright\arraybackslash}p{0.35\columnwidth}|}
\hline
\hd{Parameter} & \hd{Value} & \hd{Basis} \\
\hline\hline

\multicolumn{3}{|l|}{\emph{Optics}} \\
\hline
Focal length            & 50\,mm              & representative optics \\
Aperture diameter       & 25\,mm              & representative optics ($f/2.0$) \\
Optical transmission    & 0.90                & astronomical optics \\

\hline
\multicolumn{3}{|l|}{\emph{Detector}} \\
\hline
Pixel pitch             & 13\,\textmu m       & representative CMOS APS \\
Array size              & $1024\times1024$    & STAR1000 \\
Quantum efficiency      & 0.80                & modern CMOS \\
Full well               & 100{,}000\,e$^-$    & representative CMOS APS \\
ADC depth               & 12\,bit             & generic CMOS APS \\
Gain                    & 8\,e$^-$/ADU        & generic CMOS APS \\
Read noise              & 20\,e$^-$ RMS       & generic CMOS APS \\
Dark current            & 0.5\,e$^-$/px/s     & generic CMOS APS \\

\hline
\multicolumn{3}{|l|}{\emph{Operating point}} \\
\hline
Integration time        & 1.0\,s              & programmable \\
Background level        & 200\,e$^-$/px       & assumed uniform background \\
Analysis magnitude threshold & $V = 6.0$    & chosen for this study \\

\hline
\multicolumn{3}{|l|}{\emph{Derived}} \\
\hline
Field of view           & $15.2^\circ$ square & $2\arctan(d_\mathrm{det}/2f)$ \\
Plate scale             & 53.6\,arcsec/px     & $p/f$ \\

\hline
\end{tabular}
\end{table}

Synthetic images include a Gaussian point-spread function
($\sigma=1.0$\,px, FWHM $\approx2.4$\,px), together with photon shot noise,
dark-current noise, and read noise. Pixel values saturate at the 12-bit ADC
limit of 4095\,ADU, corresponding to 32{,}760\,e$^-$ at a gain of
8\,e$^-$/ADU, below the detector full-well capacity of 100{,}000\,e$^-$.
RSOs are rendered as trails according to their apparent angular rate
$\dot{\theta}$. For an integration time $t_{\mathrm{int}}$, the angular trail
length is

\begin{equation}
L=\dot{\theta}t_{\mathrm{int}}.
\end{equation}

\begin{figure}[!t]
\centering
\includegraphics[width=\columnwidth]{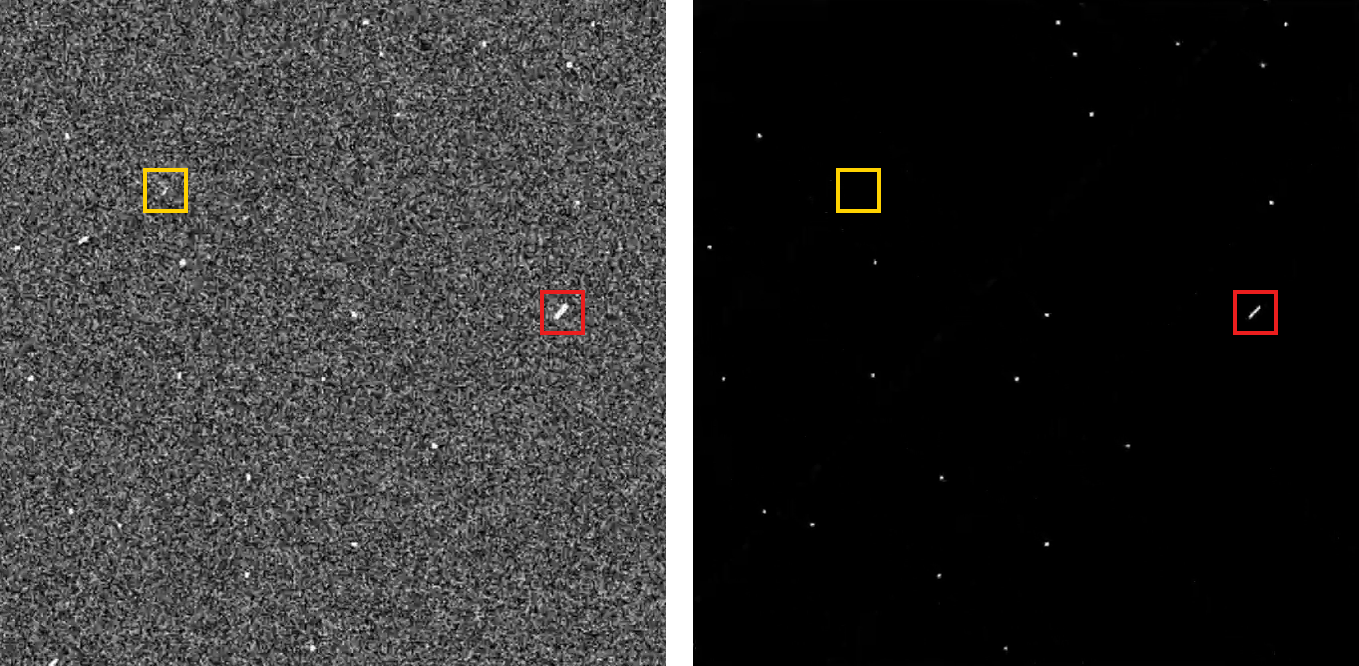}
\caption{Simulated star-tracker frame shown at white points of 360\,e$^{-}$ (left) and 32{,}000\,e$^{-}$ (right). The red box marks a clearly detected RSO streak, while the yellow box marks a fainter streak near the noise floor.}
\label{fig:ohnoise}
\end{figure}

Each trail is represented as a uniform line segment convolved with the
Gaussian point-spread function. Consequently, increasing apparent angular
rate distributes the RSO signal over more pixels, reducing the per-pixel
signal relative to a point source of the same apparent visual magnitude.
Figure~\ref{fig:ohnoise} shows a simulated frame at two display stretches, in
which a clearly detected RSO streak and a fainter streak near the noise floor
are visible.

\subsection{Dual-purpose single detection pipeline}
Each simulated frame is processed by the single detection pipeline (SDP)
summarized in Algorithm~\ref{alg:pipeline}. Connected candidate pixels
satisfying an $\mathrm{SNR}\geq4$ source-extraction threshold, consistent with
the 3--4$\sigma$ values commonly used for source detection in astronomical
image processing~\cite{cxc_celldetect}, are first grouped into sources and
classified by shape. Near-circular sources are
treated as star candidates and matched against the $V\leq5.5$ catalog subset,
after which QUEST~\cite{shuster1981quest} estimates the spacecraft attitude
from the matched stars. If fewer than four matches are obtained using the
prior attitude, Pyramid~\cite{mortari2004pyramid} performs lost-in-space star
identification.

The estimated attitude is verified by projecting the deeper \(V\leq6.5\) star catalog onto the image and confirming that at least four predicted star positions align with detected near-circular sources within the matching tolerance. Once the attitude
is verified, sources that do not correspond to predicted stars are treated
as RSO candidates. RSO measurements are therefore obtained only after the
spacecraft attitude has been established and verified, preserving the
star tracker's primary attitude-determination function.

RSO candidates are associated across consecutive frames to form tracks. A
constant-velocity Kalman filter predicts the image-plane position of each
existing track, and new detections are associated with compatible predictions.
A track is confirmed after three associated detections and terminated after
five consecutive missed detections. These thresholds were empirically tuned in
simulation to suppress false-positive tracks
while maintaining track continuity through
intermittent detection losses. The resulting confirmed tracks provide
the time-resolved angular measurements used in the surveillance analysis;
orbit determination from these measurements is outside the scope of this
study.

\begin{algorithm}[t]
\caption{SDP - Dual-purpose processing of frame $k$}
\label{alg:pipeline}
\footnotesize
\begin{algorithmic}[1]

\Require Image $I_k$; Hipparcos subsets $C_{5.5}$ and $C_{6.5}$;
         previous attitude $R_{k-1}$; track set $\mathcal{T}$
\Ensure Verified attitude $R_k$; updated RSO tracks $\mathcal{T}$

\Statex \textbf{Stage 1 --- Source extraction}
\State $\mathcal{O}\gets$ connected image features of 2--500\,px satisfying
       $\mathrm{SNR}\geq4$
       \Comment{$\mathcal{O}$: extracted sources}

\Statex \textbf{Stage 2 --- Shape classification}
\State $\mathcal{S}\gets
       \{o\in\mathcal{O}:a(o)\leq1.5\}$
       \Comment{$a(o)$: major/minor axis ratio}

\Statex \textbf{Stage 3 --- Star identification}
\State $\mathcal{P}\gets\emptyset$
       \Comment{matched image--catalog star pairs}
\If{$R_{k-1}\neq\emptyset$}
    \State $\mathcal{P}\gets$ match $\mathcal{S}$ to $C_{5.5}$ using
           the projected prior attitude $R_{k-1}$
\EndIf
\If{$|\mathcal{P}|<4$}
    \State $\mathcal{P}\gets
    \Call{Pyramid}{\mathcal{S},C_{5.5}}$~\cite{mortari2004pyramid}
\EndIf

\Statex \textbf{Stage 4 --- Attitude determination}
\State $R_k\gets
       \Call{QUEST}{\mathcal{P}}$~\cite{shuster1981quest}

\Statex \textbf{Stage 5 --- Attitude verification}
\State $\mathcal{C}_k\gets C_{6.5}$ projected through $R_k$
       \Comment{predicted star locations}
\If{at least four sources in $\mathcal{S}$ match $\mathcal{C}_k$}
    \State Accept $R_k$
\Else
    \State Reject $R_k$ and set $\mathcal{C}_k\gets\emptyset$
\EndIf

\Statex \textbf{Stage 6 --- RSO candidate selection}
\If{$R_k$ is verified}
    \State $\mathcal{D}\gets
    \{o\in\mathcal{O}:o\text{ lies more than }10\,\mathrm{px}
    \text{ from every star in }\mathcal{C}_k\}$
    \Comment{$\mathcal{D}$: RSO candidates}
\Else
    \State $\mathcal{D}\gets\emptyset$
\EndIf

\Statex \textbf{Stage 7 --- Temporal tracking}
\State $\mathcal{T}\gets
       \Call{KalmanUpdate}{\mathcal{T},\mathcal{D}}$
\State Confirm tracks with $\geq3$ associated detections, and terminate tracks after 5 consecutive misses

\end{algorithmic}
\end{algorithm}

\subsection{Simulation scenario}
\label{sec:scenario}
The simulation uses a constellation comprising
80 equally distributed observers with 40 in each orbital ring and three optical heads per
satellite. The NEqO and SSO rings represent Singapore's
near-equatorial satellite operations and widely
used sun-synchronous Earth-observation missions,
allowing passive RSO surveillance to be assessed
under contrasting solar illumination, observation
ranges, and relative-motion conditions.
Smaller constellation cases are formed by selecting uniformly spaced subsets from the two rings. The RSO population comprises 10{,}592
Starlink TLEs available on 18 June 2026. Each simulation run spans 24\,h with a
5\,s sampling interval, resulting in 17{,}281 simulated frames per sensor
feed.

All RSOs are modeled as uniform spheres with a
common albedo of $\rho=0.17$ and diffuse--specular
mixing coefficient $\beta=0.90$, as defined in
\ssec{sec:photometric}. The RSO reference diameter is 3\,m,
approximating the Starlink main-body size. Based on the constellation-size
analysis in Section~\ref{sec:results}, the size--sensitivity scenarios use a
16-satellite mixed configuration with eight near-equatorial and eight SSO
observers (Figure~\ref{fig:scene16}). Target diameters of 50\,cm, 20\,cm,
10\,cm, 5\,cm, and 1\,cm are then evaluated in separate scenarios using the
same observer and RSO orbits. This isolates the effect of target size on
detectability while preserving the observing geometry.

At 1\,cm, the simulated RSO signal is insufficient for the SDP to produce
confirmed detections under the modeled sensor and noise conditions.
Consequently, the sensor sensitivity required for centimeter-class targets is
determined from the ground-truth apparent visual magnitudes computed from the
propagated geometry and Eq.~(\ref{eq:vmag}), rather than from SDP-confirmed
detections.

\subsection{Simulation metrics}
\label{sec:metrics}

A satellite \emph{observes} an RSO when the object enters the FOV of any of
its three optical heads. \emph{Catalog coverage} is the number of unique RSOs
observed at least once. A \emph{pass} is one continuous transit through a
single optical head, and its \emph{span} is the corresponding dwell time.
The 5\,s simulation sampling interval sets the minimum measurable span.

Repeated observations are characterized by multiple-observation coverage and
re-observation cadence. \emph{Multiple-observation coverage} counts RSOs
satisfying the $V\leq6$ analysis threshold that are detected in at least two
distinct passes. For cadence, observations are expected at successive orbital
periods from the first detection, with detections within $\pm1$\,h accepted
and used to update the next expected observation. An RSO satisfies a $p$\,h
cadence when the interval between successive accepted observations does not
exceed $p$\,h during the 24\,h simulation period.

Multi-observer performance is evaluated through simultaneous observation. An
RSO is \emph{co-visible} when it lies within the FOVs of two or more
satellites at the same instant and \emph{co-detected} when the corresponding
observations are confirmed by the SDP. \emph{Pairwise co-detection} and
\emph{triple co-detection} denote the simultaneous detection of an RSO by at least two and three
observers, respectively, providing spatially separated lines of sight for
triangulation.

Performance is evaluated at three levels to separate geometric, photometric,
and processing losses. \emph{Geometric metrics} are obtained directly from
the propagated geometry and include catalog coverage, pass span, slant range,
and solar phase angle. \emph{Photometric metrics} additionally account for
target size, albedo, and illumination through the apparent visual magnitude model;
the $V=6$ threshold is applied where a conservative star-tracker
sensitivity is required. \emph{Detection metrics} use SDP-confirmed tracks
and therefore include losses from source extraction, attitude verification,
and temporal tracking. The same $V=6$ threshold is applied when comparing
photometric and SDP-confirmed populations.

Each SDP-confirmed track is matched to the simulated catalog to identify the
RSO that generated it. For every detection in the track, the nearest in-FOV
RSO is identified from the propagated ground truth. The RSO identified most
often across the track is assigned as the catalog match.

Table~\ref{tab:populations} defines the RSO populations used in the subsequent
analyses. Of the 10{,}592 simulated RSOs, 9{,}509 enter at least one FOV of
the full 80-observer constellation during the 24\,h simulation period. This population
defines the geometric coverage ceiling of the adopted orbit and boresight
configuration. The size--sensitivity analysis instead uses the 16-satellite
configuration. Of the 9{,}501 RSOs that enter its FOVs, 9{,}484 are sunlit
during at least one observation and therefore have a defined apparent visual
magnitude. These 9{,}484 RSOs form the reference population for the
photometric completeness analysis.

\begin{table}[!ht]
\centering
\footnotesize
\caption{RSO populations used in the analysis}
\label{tab:populations}
\setlength{\tabcolsep}{3pt}
\renewcommand{\arraystretch}{1.12}

\begin{tabular}{
|>{\raggedright\arraybackslash}p{0.53\columnwidth}
|>{\centering\arraybackslash}p{0.16\columnwidth}
|>{\centering\arraybackslash}p{0.16\columnwidth}|
}
\hline
\textbf{Population / condition} &
\textbf{16 sats} &
\textbf{80 sats} \\
\hline\hline

Total simulated catalog
& \multicolumn{2}{c|}{10{,}592} \\

Geometric coverage ceiling
& \multicolumn{2}{c|}{9{,}509} \\

Enter $\geq 1$ FOV
& 9{,}501 & 9{,}509 \\

Sunlit in FOV
& 9{,}484 & 9{,}507 \\

Reach $V\leq6$ in FOV
& 9{,}443 & 9{,}468 \\

SDP-confirmed
& 9{,}395 & 9{,}466 \\

SDP-confirmed, $V\leq6$
& 9{,}387 & 9{,}444 \\

\hline
\end{tabular}
\end{table}

\section{Results}
\label{sec:results}

The results first establish the accuracy of the attitude and RSO measurements
produced by the MOST framework. We then examine how constellation size affects coverage,
re-observation cadence, and simultaneous multi-observer detection. Finally, we evaluate how target size, sensor sensitivity, and observer
orbital plane determine RSO detectability.

\subsection{Measurement and attitude accuracy}
\label{sec:quality}
\label{sec:attitude}

The 3\,m RSO scenario is first used to evaluate the reliability and accuracy
of the attitude solutions, since each RSO line-of-sight measurement depends
on the corresponding estimated attitude. Over the 24\,h simulation period
with 5\,s sampling, 91.7\% of frames produce a verified attitude solution.
The remaining frames predominantly yield no solution (8.3\%), while only
0.012\% produce an estimated attitude that subsequently fails verification.
Among the verified solutions, the median boresight error is 1.22\,arcsec
(0.023\,px). A small fraction of verified frames (0.18\%) has errors exceeding
$1^\circ$, caused by misidentified star patterns that satisfy the
verification criterion.

Each verified attitude is then used to express the corresponding RSO
measurement as an inertial line of sight. Across all confirmed RSO detections,
the median line-of-sight residual is 1.94\,arcsec, corresponding to 0.036\,px
at the modeled plate scale of 53.6\,arcsec/px. Because the line of sight is
formed using the estimated attitude of each frame, this residual includes the
contribution of attitude error. The median streak-length error is also
sub-pixel at 0.061\,px. Thus, frames with verified attitude solutions provide
RSO angular measurements with sub-pixel median residuals. Track-to-catalog
association is also reliable in the 3\,m RSO scenario, with only
0.85\% of confirmed tracks remaining unmatched to a simulated catalog object.

Measurement accuracy alone does not determine surveillance performance; the
constellation must also reach and repeatedly observe the RSO population. We
therefore next examine how constellation size affects catalog coverage.

\subsection{Coverage and constellation sizing}
\label{sec:sizing}
\label{sec:altitude}

\begin{figure}[t]
\centering
\includegraphics[width=\columnwidth]{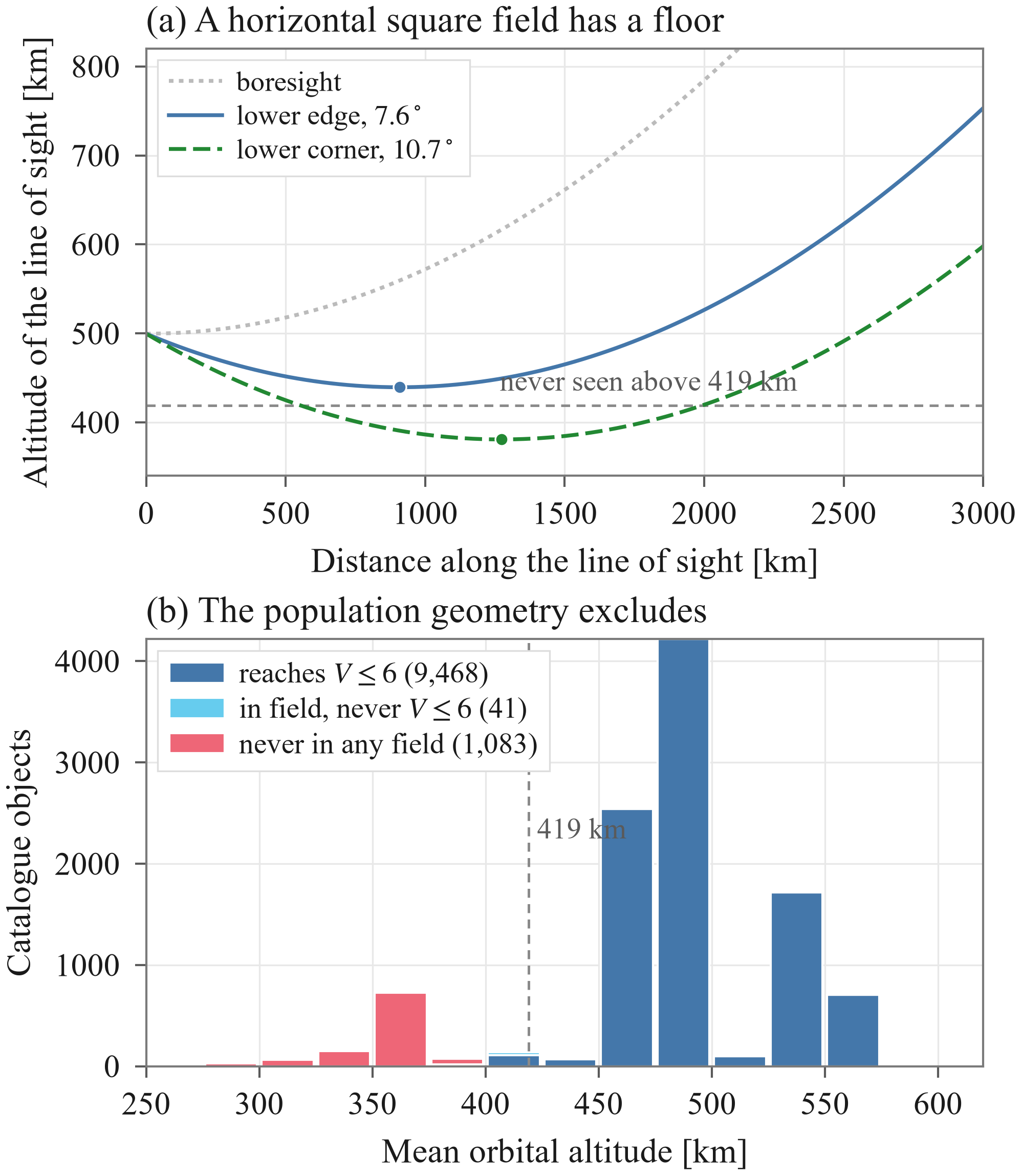}
\caption{Geometric coverage limit. (a) Minimum altitude reached by the
$15.2^\circ$ square FOV from a 500\,km observer. (b) RSO observability by
altitude: all objects above 419\,km are observed, while 1{,}083 are lost
geometrically and only 41 photometrically.}
\label{fig:altitude}
\end{figure}

The adopted orbit and boresight geometry sets an upper limit on catalog
coverage. Of the 10{,}592 simulated RSOs, 1{,}083 never enter any of the 240
sensor FOVs during the 24\,h simulation period, leaving a geometric ceiling of 9{,}509
objects, or 89.8\% of the catalog (Figure~\ref{fig:altitude}). The 1{,}083
geometrically inaccessible RSOs are all in lower orbits than the observers.
None has an altitude above 419\,km, whereas the near-equatorial observer ring
begins at 497\,km. Their median altitude is 356\,km, placing most of this
population well below the observer orbit. Because all three optical heads are
directed within the local horizontal plane, these lower-altitude objects
remain below the available FOVs.

\begin{figure}[t]
\centering
\includegraphics[width=\columnwidth]{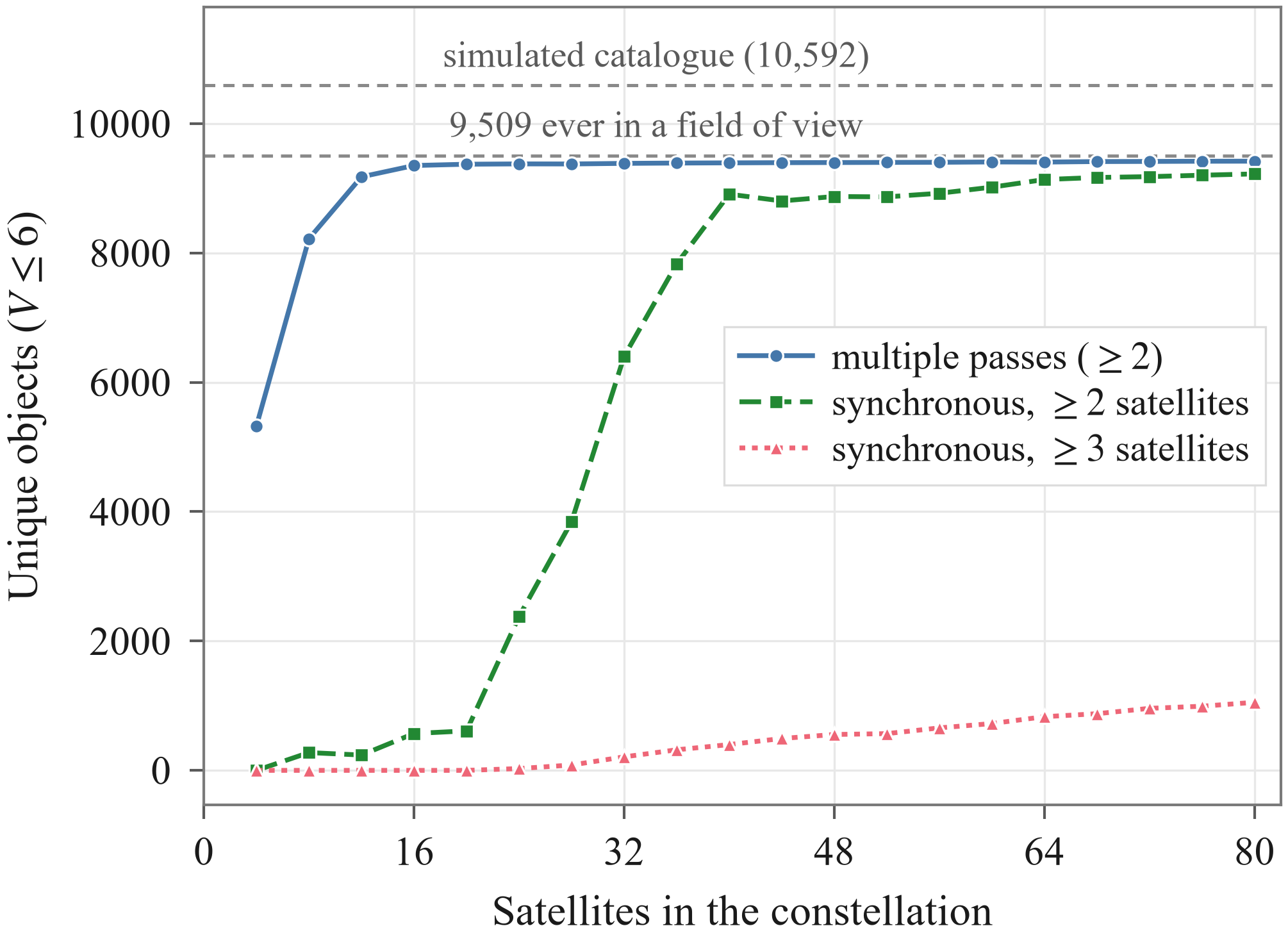}
\caption{SDP-confirmed coverage and co-detection versus
constellation size for the mixed near-equatorial/SSO architecture. Coverage
saturates before the pairwise ($\geq2$) and triple ($\geq3$) co-detections.}
\label{fig:metrics}
\end{figure}

Unique-object coverage approaches this ceiling rapidly as observers are
added. As shown in Figure~\ref{fig:metrics}, the multiple-pass coverage curve
saturates near 16 satellites, whereas the pairwise ($\geq2$-satellite)
co-detection curve rises later and plateaus below it, and the triple ($\geq3$-satellite)
curve remains much lower, indicating that co-detection is more
limited than repeat coverage. The 16-satellite mixed configuration places 9{,}501 of the 9{,}509
geometrically observable RSOs within an FOV during the 24\,h simulation period.
Increasing the constellation to 80 satellites adds only eight unique objects,
while the mean number of passes per object increases from approximately 61 to
303. 
The 16-satellite mixed configuration is selected for the size–sensitivity analysis because it achieves near-saturated unique-object coverage with relatively few observers. An equal allocation of eight observers per orbital ring provides a balanced reference for evaluating the contributions of the NEqO and SSO geometries.
Beyond 16 observer satellites,
additional observers contribute primarily through repeated and simultaneous
observations, examined in the following subsections.

\subsection{Re-observation cadence}
\label{sec:cadence}

\begin{figure}[t]
\centering
\includegraphics[width=\columnwidth]{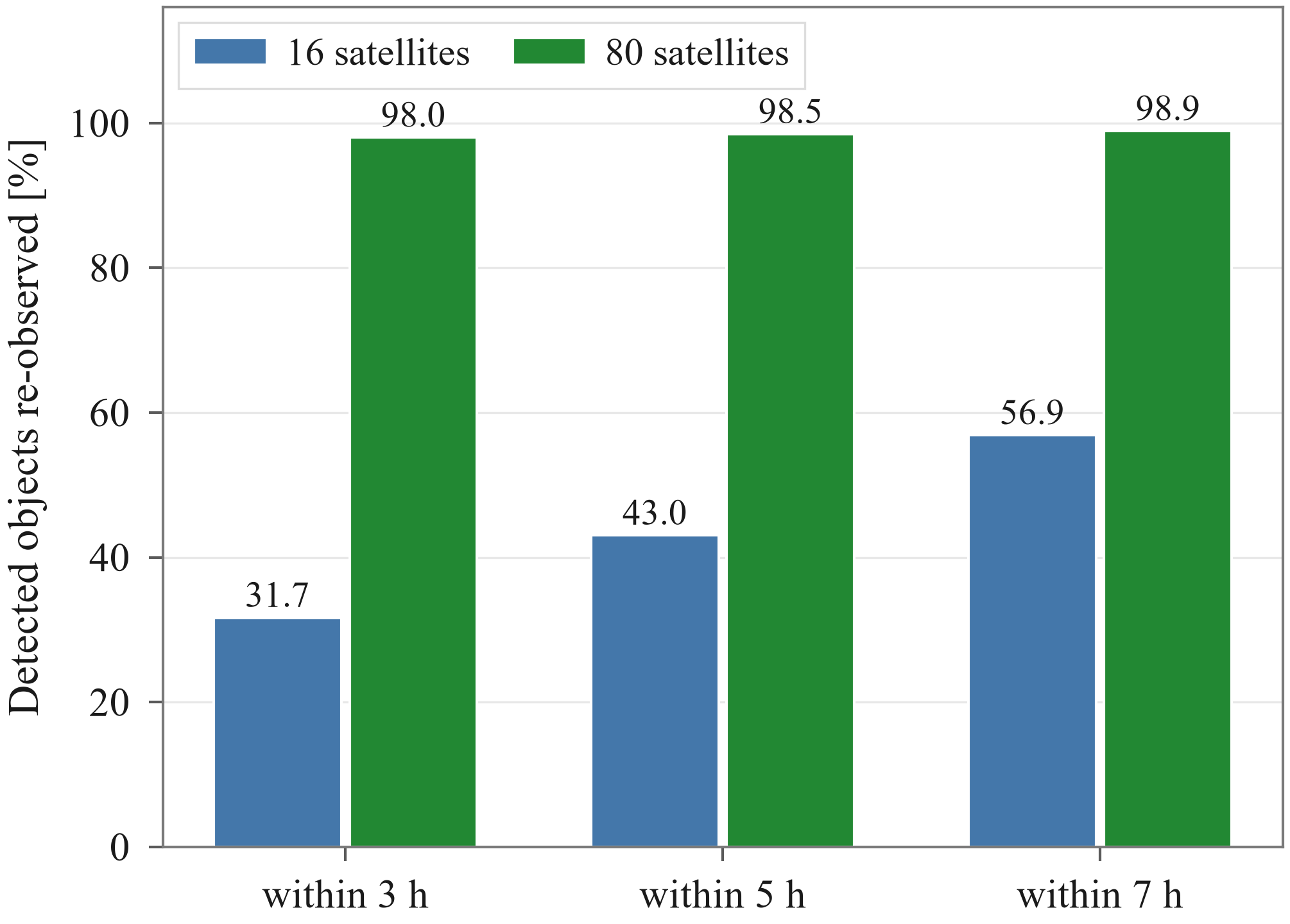}
\caption{Re-observation cadence for the mixed constellation at 16 and 80
satellites, showing the fraction of detected RSOs satisfying the 3, 5, and
7\,h cadence criteria over the 24\,h simulation period.}
\label{fig:cadence}
\end{figure}

\begin{figure*}[t]
\centering
\includegraphics[width=0.92\textwidth]{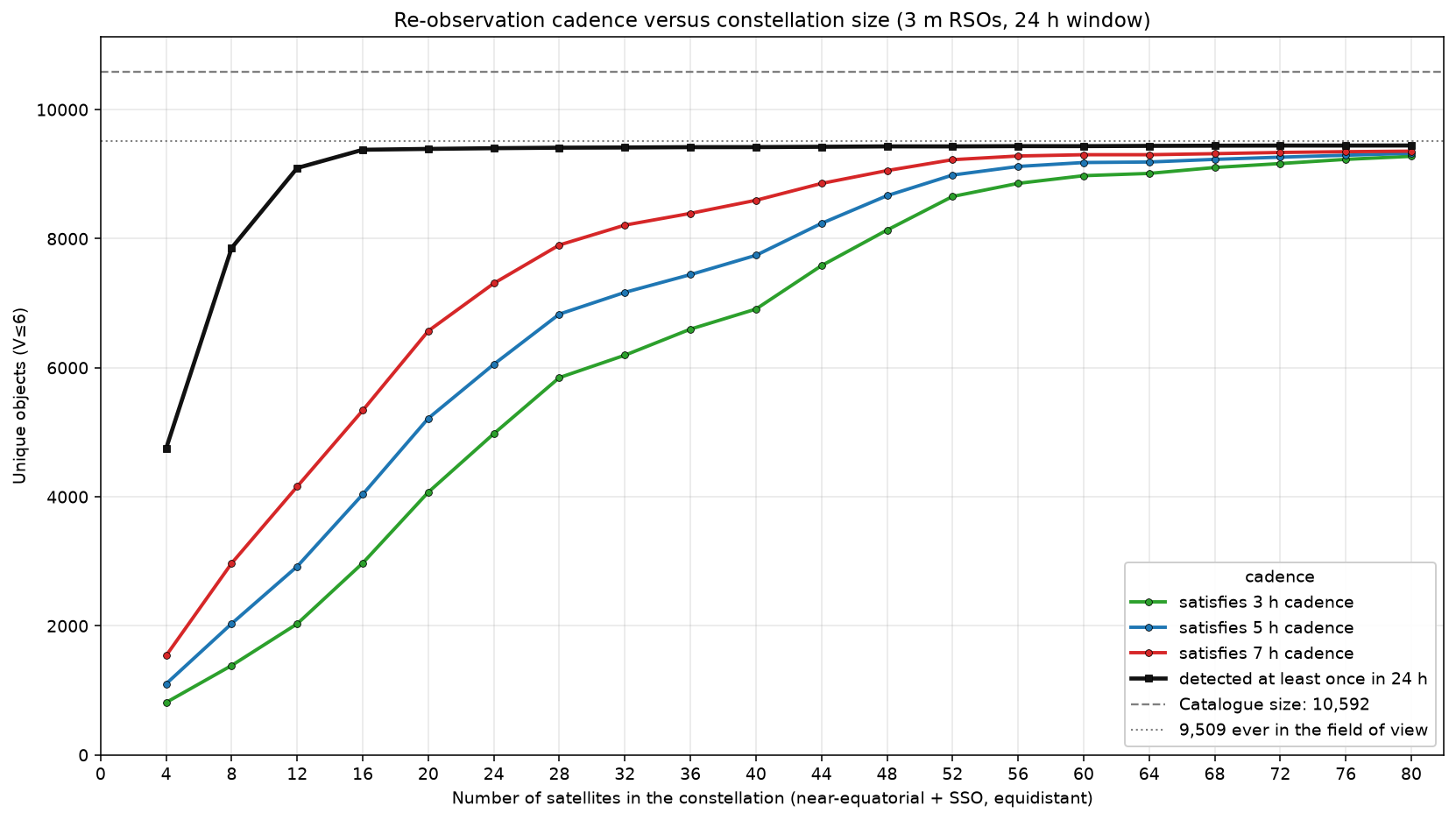}
\caption{SDP-detected RSOs versus mixed-constellation size, showing
24\,h detection and sustained 3, 5, and 7\,h re-observation cadences.
Detection saturates near 12--16 satellites while cadence continues to improve.}
\label{fig:cadencedet}
\end{figure*}

Although unique-object coverage is nearly saturated at 16 satellites,
additional observers can improve how frequently each RSO is revisited. We
evaluate re-observation cadence at three intervals (3, 5, and 7\,h) over
the 24\,h simulation period as shown in Figures~\ref{fig:cadence} and~\ref{fig:cadencedet}.
At the 16-satellite operating point, 31.7\%, 43.0\%, and 56.9\% of the
9{,}395 detected RSOs satisfy the 3, 5, and 7\,h cadence criteria,
respectively. With 80 observers, these fractions increase to 98.0\%, 98.5\%,
and 98.9\%.

These percentages are calculated over SDP-detected objects rather than the
full catalog. At 80 satellites, the 7\,h criterion is satisfied by 9{,}362 of
9{,}466 detected RSOs (98.9\%), corresponding to 88.4\% of the full catalog.
Applying the conservative $V=6$ threshold gives a similar result:
9{,}356 of 9{,}444 detected objects (99.1\%), or 88.3\% of the catalog. The
remaining 88 objects miss at least one expected re-observation during the
24\,h simulation period. Thus, beyond the coverage operating point, additional observers improve
re-observation cadence and increase opportunities for simultaneous
multi-observer detection, examined next.

\subsection{Simultaneous multi-observer detection}
\label{sec:sync}

Simultaneous observations provide spatially separated lines of sight that can
support triangulation, whereas a single angles-only observer measures
direction without directly measuring range~\cite{xie2025angleonly}. The
additional optical heads contribute primarily to this multi-observer geometry
rather than to repeated coverage. Using only the ram head of the 80-satellite
constellation yields 9{,}351 objects detected in two or more passes, compared
with 9{,}420 using all three heads, an increase of only 0.7\%.

\begin{table}[t]
\centering\footnotesize
\caption{Constellation coverage over 24\,h. FOV and span metrics are geometric; co-detection metrics are SDP-confirmed detections.}
\label{tab:coverage}

\begin{tabular}{|l|r|r|r|}
\hline
\hd{Metric} & \hd{Near-eq.\ 40} & \hd{SSO 40} & \hd{Mixed 80} \\
\hline\hline

Objects in FOV
& 9{,}444 & 9{,}486 & 9{,}509 \\

\% of catalog
& 89.2 & 89.6 & 89.8 \\

Passes per object (mean)
& 127 & 177 & 303 \\

Median span per sat [s]
& 35 & 15 & 20 \\

Co-detected by $\ge2$ sats
& 9{,}163 & 7{,}072 & 9{,}223 \\

Co-detected by $\ge3$ sats
& 0 & 63 & 1{,}052 \\

\hline
\end{tabular}

\tnote{Co-detected rows are SDP-confirmed; geometric co-visibility at 80
satellites is 9{,}402 ($\ge2$) and 2{,}113 ($\ge3$).}
\end{table}

The effect is larger for simultaneous viewing. Geometrically, 9{,}402 RSOs
are co-visible to at least two satellites and 2{,}113 to at least three.
After SDP processing, 9{,}223 remain as pairwise co-detections and
1{,}052 as triple co-detections (Table~\ref{tab:coverage}). The SDP therefore
retains most pairwise co-visibility but approximately half of the geometric
triple co-visibility.

\begin{figure*}[t]
\centering
\includegraphics[width=0.86\textwidth]{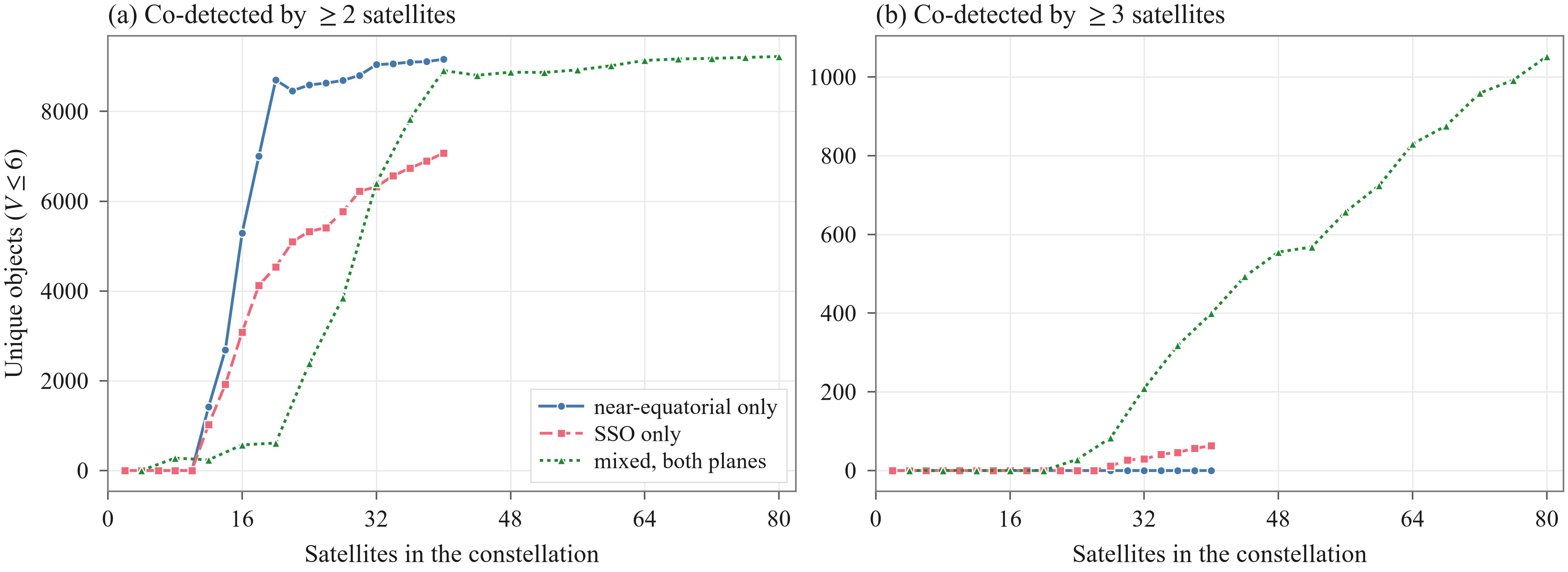}
\caption{SDP-confirmed co-detections by $\geq2$ (a) and $\geq3$ (b)
satellites versus constellation size. Mixed-plane configurations produce
the most triple co-detections: at 40 satellites, 399 objects for the mixed
layout versus 63 for the SSO ring and none for the near-equatorial ring.}
\label{fig:sync}
\end{figure*}

Both optical-head orientation and orbital-plane diversity contribute to
triple co-detections. Using the two cross-track heads alone yields 625
triple co-detections, while the ram head alone provides 363; all three heads together
provide 1{,}052. Orbital-plane diversity has a similarly strong effect. At
40 satellites, the mixed configuration yields 399 triple co-detections,
compared with 63 for the SSO configuration and none for the near-equatorial
configuration (Figure~\ref{fig:sync}).

Triple co-detection also emerges later than unique-object coverage. The
16-satellite operating point provides 570 pairwise co-detections but no triple
co-detections. Triple co-detection first appears at approximately 24 satellites,
with 28 objects, and increases to 209 at 32 satellites and 399 at 40.
Constellation scaling therefore produces three distinct behaviors:
unique-object coverage approaches saturation near 16 satellites,
re-observation cadence continues to improve beyond this point, and substantial
triple co-detection emerges only at larger constellation sizes.

\subsection{Detectability versus object size}
\label{sec:magnitude}

With the 16-satellite observing geometry fixed, decreasing target size
primarily reduces apparent brightness rather than geometric accessibility.
At the conservative $V=6$ threshold, photometric completeness decreases
from 99.6\% for 3\,m objects to 17.8\% at 50\,cm and 0.8\% at 20\,cm
(Table~\ref{tab:sizes}). Reflected flux scales with cross-sectional area
($F\propto d^2$), so reducing the diameter from $d_1$ to $d_2$ incurs a
magnitude penalty of $\Delta V=5\log_{10}(d_1/d_2)$, or approximately
1.5 magnitudes for each halving of diameter. Consequently, 90\% completeness
requires limiting magnitudes of $V=8.25$ at 50\,cm, $V=11.75$ at 10\,cm,
and $V=16.75$ at 1\,cm.

\begin{table}[!htb]
\centering
\footnotesize
\caption{Photometric detectability versus object size for the 16-satellite
mixed constellation. Values show the fraction of 9{,}484 sunlit in-FOV RSOs
recovered at each magnitude limit and the limits required for 50\%, 90\%, and
99\% completeness.}
\label{tab:sizes}
\setlength{\tabcolsep}{3pt}
\renewcommand{\arraystretch}{1.12}

\begin{tabular}{|l|r|r|r|r|r|r|}
\hline

\multicolumn{7}{|l|}{\emph{Fraction of sunlit in-FOV RSOs recovered at an assumed limiting magnitude}} \\
\hline
\hd{Diameter}
& \hd{$V\!\le\!6$}
& \hd{$V\!\le\!8$}
& \hd{$V\!\le\!10$}
& \hd{$V\!\le\!12$}
& \hd{$V\!\le\!14$}
& \hd{$V\!\le\!16$} \\
\hline\hline

3\,m   & 99.6 & 99.9 & 100.0 & 100.0 & 100.0 & 100.0 \\
50\,cm & 17.8 & 88.5 &  99.6 &  99.9 & 100.0 & 100.0 \\
20\,cm &  0.8 & 18.0 &  88.7 &  99.6 &  99.9 & 100.0 \\
10\,cm &  $<$0.1 &  2.4 &  31.8 &  94.9 &  99.7 & 100.0 \\
5\,cm  &  0.0 &  0.0 &   5.1 &  51.4 &  98.1 &  99.9 \\
1\,cm  &  0.0 &  0.0 &   0.0 &   0.1 &  10.1 &  73.9 \\

\hline
\multicolumn{7}{|l|}{\emph{Limiting magnitude required to reach a given completeness}} \\
\hline

\hd{Diameter}
& \multicolumn{2}{c|}{\hd{50\%}}
& \multicolumn{2}{c|}{\hd{90\%}}
& \multicolumn{2}{c|}{\hd{99\%}} \\
\hline\hline

3\,m
& \multicolumn{2}{c|}{3.25}
& \multicolumn{2}{c|}{4.25}
& \multicolumn{2}{c|}{5.50} \\

50\,cm
& \multicolumn{2}{c|}{7.00}
& \multicolumn{2}{c|}{8.25}
& \multicolumn{2}{c|}{9.50} \\

20\,cm
& \multicolumn{2}{c|}{9.00}
& \multicolumn{2}{c|}{10.25}
& \multicolumn{2}{c|}{11.50} \\

10\,cm
& \multicolumn{2}{c|}{10.50}
& \multicolumn{2}{c|}{11.75}
& \multicolumn{2}{c|}{13.00} \\

5\,cm
& \multicolumn{2}{c|}{12.00}
& \multicolumn{2}{c|}{13.25}
& \multicolumn{2}{c|}{14.50} \\

1\,cm
& \multicolumn{2}{c|}{15.50}
& \multicolumn{2}{c|}{16.75}
& \multicolumn{2}{c|}{18.00} \\

\hline
\end{tabular}
\end{table}

\begin{figure*}[t]
\centering
\includegraphics[width=\textwidth]{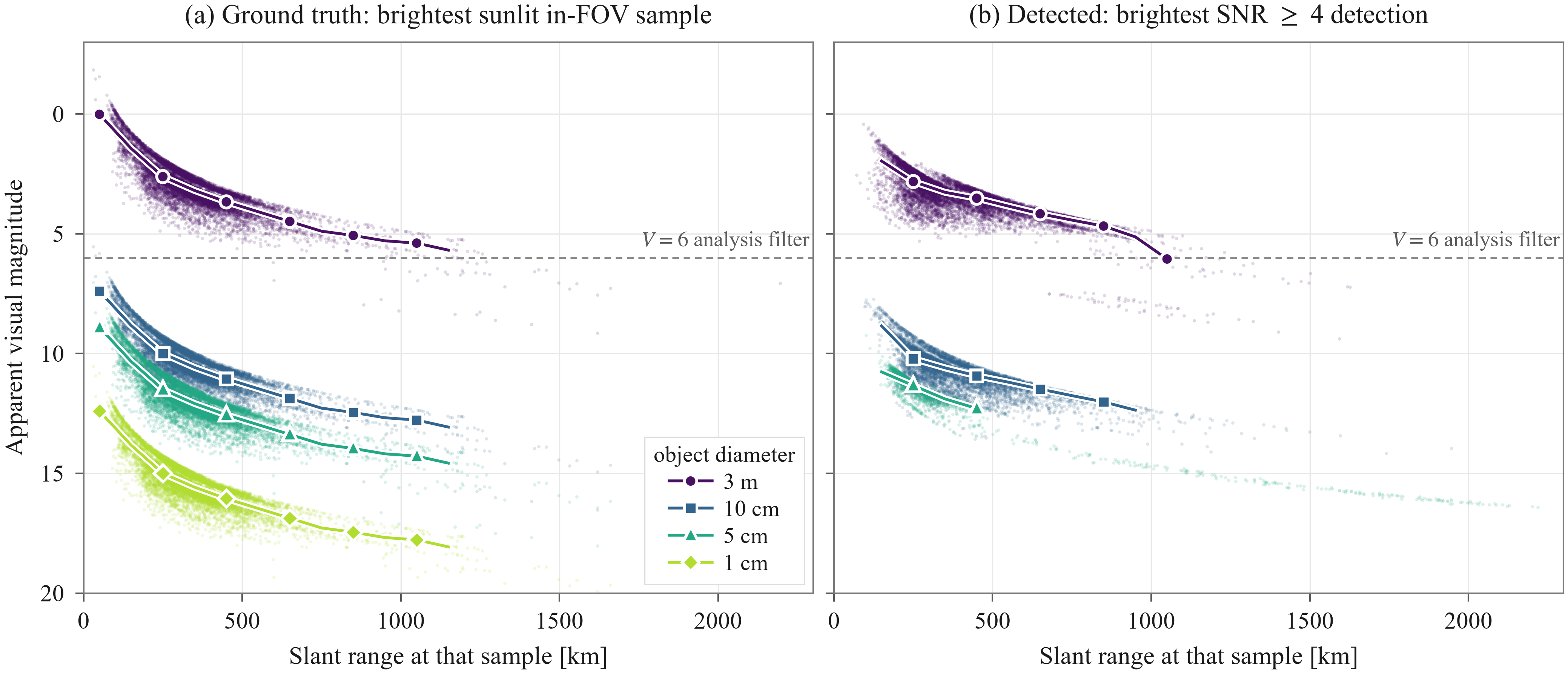}
\caption{Apparent visual magnitude versus slant range by object size: (a) brightest
sunlit in-FOV observation over the 16-satellite mixed configuration and (b)
brightest SDP detection over all feeds of each scenario. Median trends
are shown by size, with the $V=6$ analysis threshold indicated.}
\label{fig:rangemag}
\end{figure*}

The corresponding detection range decreases rapidly with target size
(Figure~\ref{fig:rangemag}). A 3\,m object can reach the $V=6$ threshold
at ranges up to 1{,}258\,km. In contrast, a 10\,cm object must approach
within 49\,km, while no 5\,cm or 1\,cm object reaches $V\leq6$ in the
simulated encounters.

Such close approaches are rare. For 99\% of the objects in the 16-satellite
configuration, the range at the brightest observation exceeds 100.9\,km.
The median range is 318.4\,km, and the minimum range is 30.4\,km.
Consequently, a 1\,cm object remains faint even during favorable encounters,
reaching $V=10.5$ at best and approximately $V=15.5$ under typical
conditions.

Because the same RSO trajectories and observer geometry are used for every
diameter, the geometric ceiling is unchanged across the size scenarios. The
reduction in completeness with decreasing diameter is therefore photometric.
For the modeled star-tracker sensitivity, 3\,m objects are recovered almost
completely, whereas detections of objects at 10\,cm and below require
increasingly favorable combinations of range, illumination, phase angle, and
sensor sensitivity.

At 5\,cm, the SDP also produces a large number of tracks that cannot be
associated with the simulated catalog: 22{,}528 of 32{,}720 confirmed tracks
(68.9\%). This behavior indicates that extraction becomes unreliable near the
modeled noise floor and reinforces the use of ground-truth photometry, rather
than SDP detections alone, to establish sensor requirements for the smallest
targets.

\subsection{Orbital-plane observing geometry}
\label{sec:planes}

The near-equatorial and SSO configurations reach nearly the same number of
RSOs, but they observe them under different range and illumination
conditions. The 40-satellite near-equatorial and SSO rings place 9{,}444 and
9{,}486 objects within an FOV, respectively (Table~\ref{tab:coverage}).
The near-equatorial ring lies beneath the inclined Starlink shells, allowing
the RSO population to cross its orbital plane at comparatively short range.
The SSO ring, by contrast, spends much of each revolution at high latitudes that
82\% of the catalog never reaches. Close approaches are therefore less
frequent from the SSO ring: encounters within 150\,km occur twelve times more
often from the near-equatorial ring. Shorter range directly increases
apparent brightness through the $5\log_{10}r$ dependence in
Eq.~(\ref{eq:vmag}). These more frequent close approaches shift the
near-equatorial observations toward the bright end of the magnitude
distribution.

\begin{figure}[t]
\centering
\includegraphics[width=\columnwidth]{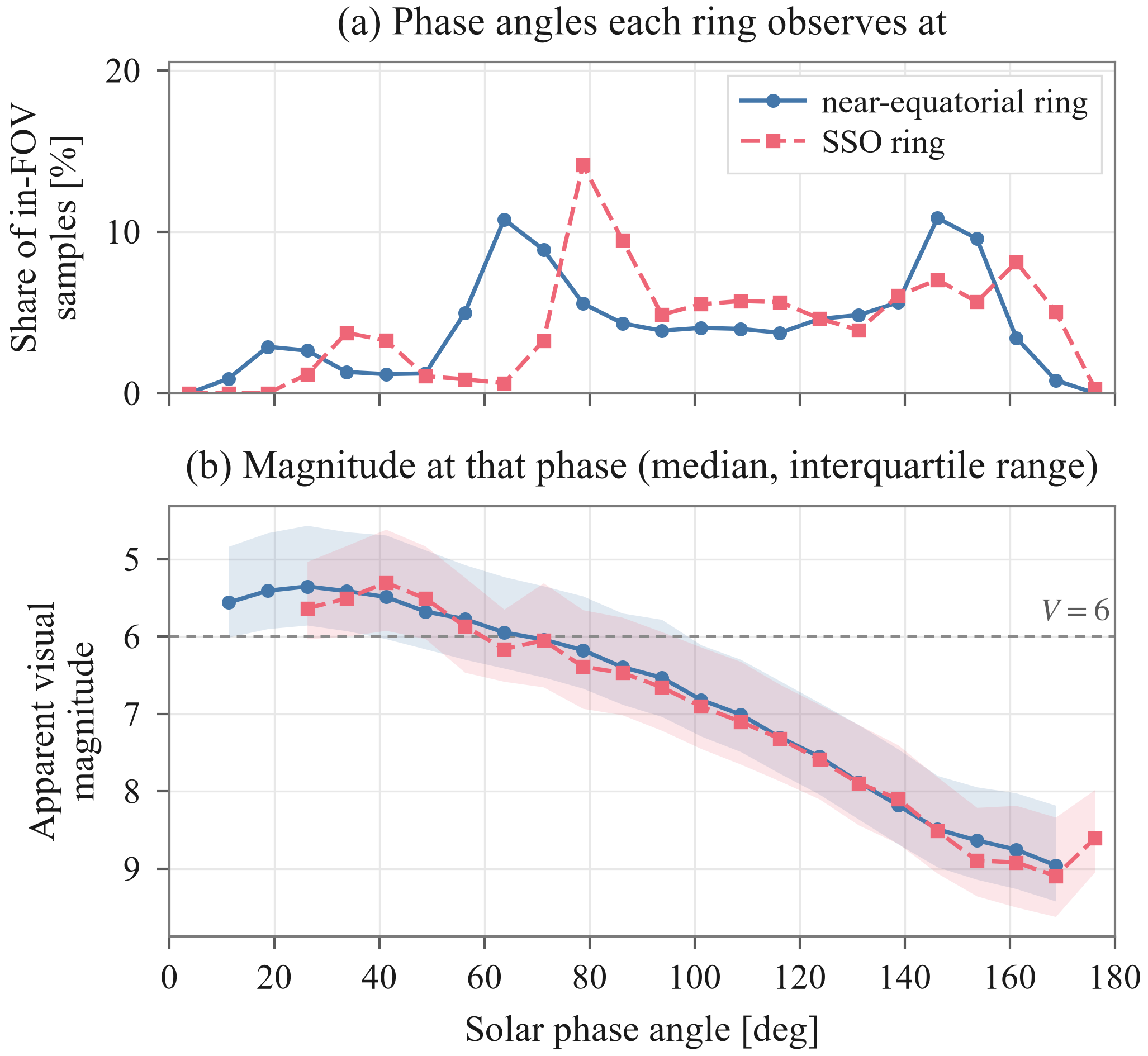}
\caption{Solar phase-angle geometry for the 3\,m RSO scenario: (a) phase-angle
distributions by orbit and (b) corresponding apparent visual magnitude. Smaller
phase angles produce brighter observations under the adopted photometric
model, and the near-equatorial ring samples these favorable angles more
frequently.}
\label{fig:phasemag}
\end{figure}

Illumination geometry provides a second advantage for the near-equatorial
ring (Figure~\ref{fig:phasemag}). At smaller solar phase angles, the observer
views a larger fraction of the illuminated side of the RSO, producing a
brighter observation. Larger phase angles generally produce fainter
observations under the adopted diffuse--specular model. The near-equatorial
ring samples this favorable low-phase-angle region more frequently. Eight
percent of its ram-head observations occur below $20^\circ$ phase, whereas
the SSO ram head has no observations below $20^\circ$ and its cross-track
heads have none below $65^\circ$. Because both rings use the same
photometric model, these brightness differences arise from the phase-angle
distributions produced by their orbital geometry. The magnitude of this
effect depends on the SSO local time of ascending node and the simulated
epoch, as discussed in \ssec{sec:limitations}.

\begin{figure*}[t]
\centering
\includegraphics[width=0.92\textwidth]{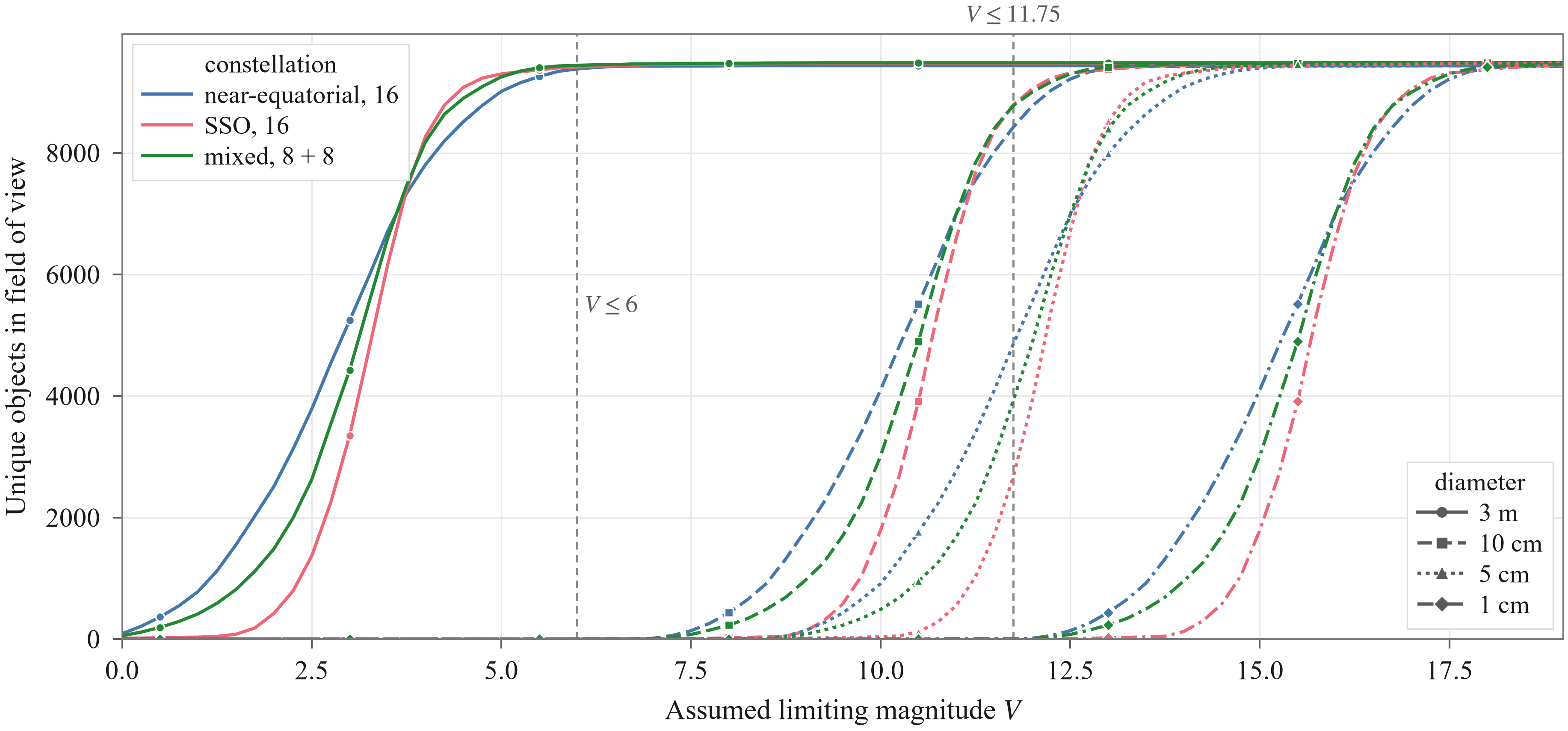}
\caption{RSO observability versus sensor magnitude limit for 16-satellite
near-equatorial, SSO, and mixed configurations across four object sizes.
Curves saturate at their geometric limits; dashed lines mark $V=6$ and the
10\,cm 90\%-completeness threshold.}
\label{fig:completeness}
\end{figure*}

The relative value of the two orbital planes therefore depends on the
surveillance objective. If the objective is high completeness for a specified
RSO size class, the sensor must be sufficiently sensitive to detect most
geometrically accessible objects. In this regime, the slightly higher
geometric ceiling of the SSO configuration provides greater completeness. If
the objective is instead to extend detection toward the smallest RSOs
accessible to a given optical head, these targets lie near the sensor limiting
magnitude and only a fraction of the population is detectable. The more
favorable range and illumination geometry of the near-equatorial
configuration then becomes more important, allowing more of these faint
objects to cross the detection threshold. This effect is reflected in the
14--23-fold increase in detected 1--10\,cm objects near the sensitivity limit
(Figure~\ref{fig:completeness} and Table~\ref{tab:planes}).

\begin{table}[t]
\centering\footnotesize
\caption{Objects within the stated magnitude cutoff for 16-satellite
near-equatorial and SSO configurations: (a) near the sensitivity limit and
(b) well beyond it. Ratio denotes near-equatorial/SSO.}
\label{tab:planes}

\begin{tabular}{|l|l|r|r|r|}
\hline

\multicolumn{5}{|l|}{\emph{(a) Near the sensitivity limit}} \\
\hline
\hd{Diameter} & \hd{Cutoff} & \hd{Near-eq.\ 16} & \hd{SSO 16} & \hd{Ratio} \\
\hline\hline

10\,cm & $V\le8$  & 435     & 21      & 20.7 \\
5\,cm  & $V\le10$ & 912     & 40      & 22.8 \\
1\,cm  & $V\le14$ & 1{,}772 & 127     & 14.0 \\

\hline
\multicolumn{5}{|l|}{\emph{(b) Well beyond the sensitivity limit}} \\
\hline
\hd{Diameter} & \hd{Cutoff} & \hd{Near-eq.\ 16} & \hd{SSO 16} & \hd{Ratio} \\
\hline\hline

3\,m   & $V\le6$  & 9{,}383 & 9{,}415 & 1.00 \\
10\,cm & $V\le12$ & 8{,}774 & 9{,}054 & 0.97 \\
5\,cm  & $V\le14$ & 9{,}082 & 9{,}315 & 0.97 \\

\hline
\end{tabular}
\end{table}

Orbital plane also affects how long an RSO remains within a sensor FOV. The
near-equatorial ring provides a mean pass span of 40.8\,s, compared with
22.8\,s for the SSO ring, while the SSO configuration produces 39\% more
passes per object (Table~\ref{tab:passdur}). This difference arises from the
relative motion between the observers and the predominantly prograde RSO
population. The $10^\circ$ near-equatorial observers move more nearly with
the RSO population, producing slower apparent motion and longer dwell times.
In contrast, the $97.4^\circ$ SSO observers cross the same population at
larger relative angles, producing faster apparent motion and shorter dwell
times. The same trend remains for the sunlit observations satisfying
$V\leq6$, for which the mean spans are 26.4\,s and 13.4\,s for the
near-equatorial and SSO rings, respectively.

\begin{table}[t]
\centering\footnotesize
\caption{Mean span duration by orbit and optical head. The right-hand block
includes only sunlit observations satisfying $V\leq6$.}
\label{tab:passdur}
\setlength{\tabcolsep}{3.5pt}

\begin{tabular}{|l|r|r|c|r|r|c|}
\hline
& \multicolumn{3}{c|}{\emph{All in field of view}}
& \multicolumn{3}{c|}{\emph{Sunlit and $V \le 6$}} \\
\hline
\hd{Head} & \hd{Near-eq.} & \hd{SSO} & \hd{Ratio}
& \hd{Near-eq.} & \hd{SSO} & \hd{Ratio} \\
\hline\hline

\texttt{ram}   & 34.7 & 28.8 & 1.20 & 25.7 & 20.1 & 1.28 \\
\texttt{xt45}  & 44.6 & 20.5 & 2.17 & 28.3 & 10.9 & 2.60 \\
\texttt{xt135} & 44.8 & 20.5 & 2.18 & 25.7 &  8.6 & 3.00 \\
All heads      & 40.8 & 22.8 & 1.79 & 26.4 & 13.4 & 1.97 \\

\hline
\end{tabular}
\end{table}

Overall, the near-equatorial geometry provides more
favorable range and illumination near the sensor
sensitivity limit and longer continuous observation
arcs. The SSO geometry reaches slightly more objects
and produces more frequent passes. The equal 8/8
allocation provides a balanced reference for assessing
these complementary capabilities, while the observed
trade-offs can guide mission-specific observer allocation
and orbital-plane selection for dedicated surveillance
missions. Orbital-plane selection therefore becomes
most important when target brightness approaches
the sensor limiting magnitude.

\section{Discussion}
\label{sec:discussion}

The preceding results quantify how constellation size, sensor sensitivity,
and target size affect surveillance performance. This section discusses how
these requirements translate into a feasible SBSS architecture using
flight-ready optical sensors such as COTS star trackers. It then assesses the potential operational
value of the resulting observations and summarizes the principal design implications and limitations.

\subsection{Sensor requirements by size class}
\label{sec:hardware}

The adopted $V=6$ threshold represents a conservative sensitivity for the
modeled 25\,mm, 1\,s exposure star tracker. Reported dual-purpose star trackers span a
broader range: the SP-STR1 flight design reaches approximately $V=5.8$ for
stars and debris~\cite{castanheira2026dualpurpose}, while the same team's
22\,mm breadboard detects trailed debris to approximately $V=8.9$ at a 1\,s
exposure~\cite{filho2023breadboard}, within the $V\approx7$--9 range reported
for star trackers more generally~\cite{denver2019debris}. Table~\ref{tab:cots} maps these flight-available
sensor classes onto the size-dependent completeness requirements obtained in
Section~\ref{sec:results}.

The simulated SDP reaches fainter detections under the modeled noise
conditions. In the 3\,m RSO scenario, 99\% of confirmed detections are
brighter than $V=9.88$, while the faintest reaches $V=10.6$. This depth is
treated as an optimistic upper bound rather than a representative star-tracker
limit because the simulation does not include all sources of stray light and
background variability. The $V=6$ threshold is therefore retained for the
conservative star-tracker assessment.

For meter-class targets, this conservative threshold is sufficient. A 3\,m
RSO requires a limiting magnitude of $V=4.25$ for 90\% completeness, giving
the adopted $V=6$ threshold a 1.75\,mag margin. The sensitivity requirement
increases rapidly as target size decreases. At $V\leq6$, only 17.8\% of
50\,cm objects are recovered, while 90\% completeness requires $V=8.25$.
Ten-centimeter objects require $V=11.75$, beyond the modeled star tracker but
within the published $V=10$--12.5 sensitivity range of the 95\,mm Simera SSA
Scape100 Full Motion camera~\cite{simera_xscape}. Although dual-purpose star trackers can detect decimeter-class RSOs,
near-complete detection of this size class requires a deeper staring imager.

Centimeter-class surveillance requires substantially greater sensitivity.
A limiting magnitude of $V=14.5$ is required for 99\% completeness at 5\,cm,
while 1\,cm objects require $V=16.75$ for 90\% completeness. A
NEOSSat-class tracking telescope, with demonstrated RSO sensitivity near
$V\sim16$, would recover 99.9\% of 5\,cm objects but only 73.9\% at 1\,cm.
NEOSSat has reached approximately $V\sim19.5$ using stacking or exposures
approaching 100\,s~\cite{csa_neossat_go}, indicating that the required
sensitivity is achievable with a dedicated observing mode rather than a
conventional star-tracker exposure.

The 10\,cm target class provides a useful example of how orbital-plane
selection depends on the surveillance objective and the limiting magnitude of
the optical head. With a limiting magnitude of $V=10$, only 31.8\% of the
10\,cm population is recovered in the mixed configuration
(Table~\ref{tab:sizes}). Detection is therefore sensitivity-limited, and the
more favorable range and illumination geometry of the near-equatorial orbit
allows more 10\,cm RSOs to cross the detection threshold
(Figure~\ref{fig:completeness}). This configuration is consequently better
suited to extending detection toward faint objects near the sensor limit.

A different trade arises when high completeness of the 10\,cm population is
required. Reaching 90\% completeness requires a limiting magnitude of
approximately $V=11.75$ (Table~\ref{tab:sizes}). At this sensitivity, most
geometrically accessible 10\,cm RSOs are detectable, so the brightness
advantage of the near-equatorial geometry becomes less important. The
slightly higher geometric coverage of the SSO configuration then becomes
more beneficial. More generally, for a fixed optical-head sensitivity,
near-equatorial observers favor detection of smaller and fainter RSOs near
the sensor limit, whereas SSO observers favor higher completeness for target
sizes that lie comfortably within the available sensitivity.

\begin{table*}[t]
\centering\footnotesize
\caption{Flight-available sensor sensitivity and corresponding size-class
completeness in the 16-satellite mixed configuration.}
\label{tab:cots}
\renewcommand{\arraystretch}{1.35}

\begin{tabular}{|l|l|l|l|c|c|c|c|}
\hline
\hd{Sensor class} & \hd{Aperture} & \hd{Exposure} & \hd{Limiting $V$}
& \multicolumn{4}{c|}{\hd{Share of class recovered [\%]}} \\
\cline{5-8}
& & & & \hd{3\,m} & \hd{50\,cm} & \hd{10\,cm} & \hd{1\,cm} \\
\hline\hline

Dual-purpose star tracker (this study)
& 25\,mm
& 1\,s
& 6.0 (assumed)
& 99.6
& 17.8
& $<$0.1
& 0 \\

COTS dual-use star tracker%
~\cite{filho2025sub10,castanheira2026dualpurpose,filho2023breadboard}
& 9.5--22\,mm
& 0.2--1\,s
& 5.8--8.9
& 99.5--100
& 14.0--97.6
& $<$0.1--8.7
& 0 \\

Small COTS imager~\cite{simera_xscape}
& 95\,mm
& --
& 10--12.5
& 100
& 99.6--100
& 31.8--98.1
& 0--0.8 \\

Dedicated tracking telescope (NEOSSat class)%
~\cite{csa_neossat_go,scott2019neossat}
& 150\,mm
& up to 100\,s (tracked)
& 16
& 100
& 100
& 100
& 73.9 \\

\hline
\end{tabular}

\tnote{Row 1 uses the assumed $V=6$ threshold of this study. Row 2 spans
the $\sim$5.8\,mag limit of the 9.5\,mm SP-STR1 flight
design~\cite{castanheira2026dualpurpose,filho2025sub10} and the $\sim$8.9\,mag
trailed-debris limit of the same team's 22\,mm breadboard at
1\,s~\cite{filho2023breadboard}. Row 3 uses the published Simera SSA
Scape100 sensitivity. Row 4 uses the demonstrated $V\sim16$ RSO sensitivity
of the NEOSSat-class system and assumes target tracking; reported NEOSSat LEO
observations used 0.5--1\,s exposures~\cite{scott2019neossat}. Point-source
sensitivity does not directly transfer to trailed RSO detection, as discussed
in Section~\ref{sec:hardware}.}
\end{table*}

The sensitivity requirements for smaller RSOs raise the question of whether
the existing optical heads could reach fainter limiting magnitudes through
longer exposures. For an untasked staring sensor, however, the achievable
gain is constrained by target motion across the focal plane. In the modeled
1\,s exposures, detected RSOs have a median trail length of 13.8\,px. The
signal received by an individual pixel therefore corresponds to only
approximately 0.07\,s of the total exposure. Once the trail extends beyond
the point-spread function, increasing the exposure time distributes the
additional signal over a longer trail rather than concentrating it within the
same pixels. The resulting improvement in the per-pixel SNR used by the SDP
is therefore limited.

Observation duration imposes an additional constraint. An RSO remains within
the FOV for a mean of 40.8\,s from the near-equatorial ring and 22.8\,s from
the SSO ring (Table~\ref{tab:passdur}), limiting the continuous integration
time available to an untasked optical head. A tracking sensor instead follows
the RSO and maintains its image near a fixed position on the focal plane,
allowing longer exposures to accumulate signal within the same image region.
The deeper sensitivities associated with long exposures, such as the
approximately 100\,s observations discussed for the NEOSSat-class system,
therefore require target tracking or an equivalent line-of-sight pointing
capability.

These results define three approximate sensing regimes for the architecture
considered here. Meter-class RSOs are within the capability of dual-purpose
star trackers at the adopted sensitivity. Decimeter-class surveillance
requires a deeper staring imager, while routine centimeter-class surveillance
requires the sensitivity and target-following capability of a dedicated
tracking telescope. This progression introduces a trade between sensitivity,
field of view, and the coverage and cadence provided by each sensor. Such
dedicated sensors can complement debris-detection approaches being developed
for mega-constellation protection~\cite{daoust2023tensor}.

The sensor requirement is only one constraint on surveillance performance.
The adopted horizontal-head geometry also leaves 1{,}083 lower-altitude RSOs
outside the observable FOVs. Extending coverage to this population would
require viewing below the local horizontal or placing observers at lower
altitude. Below-horizontal viewing increases exposure to Earth-limb stray
light, while lower observer orbits increase atmospheric drag and associated
lifetime or station-keeping requirements. Increasing geometric coverage
therefore introduces additional sensor and spacecraft trade-offs rather than
a sensitivity requirement alone.

\subsection{Operational value of SBSS observations}
\label{sec:operational}

The preceding results establish the availability, cadence, and angular quality of the observations. Two covariance-propagation studies are conducted to assess how representative SBSS-derived state updates constrain propagated orbit uncertainty and their potential operational value. The first addresses the uncertainty entering conjunction assessment, and the second the continuity of orbit knowledge when ground-based tracking is disrupted. Deriving these updates by orbit determination from the simulated star-tracker measurements is left as future work.

\subsubsection{Orbit knowledge for conjunction assessment}
\label{sec:sbss_collision}

Conjunction assessment depends on orbit knowledge, because state uncertainty directly affects the estimated probability of collision, $P_c$, and the information available for collision-avoidance decisions.
To quantify how SBSS updates change this uncertainty, representative conjunctions were generated from perturbed TLE pairs, and the 73 with miss distances of 100--700\,m were retained. Ten covariance realizations per conjunction produced 730 assessment cases. For each case, the state covariance was propagated toward the time of closest approach (TCA) with and without periodic SBSS updates. Assuming an independent SBSS estimate, each uncertainty component $a$ was
fused with the propagated prior through inverse-variance weighting,

\begin{equation}
\sigma_a^{\mathrm{fused}}
=
\left[
\frac{1}{(\sigma_a^{\mathrm{prior}})^2}
+
\frac{1}{(\sigma_a^{\mathrm{SBSS}})^2}
\right]^{-1/2}.
\label{eq:covfusion}
\end{equation}

\begin{figure}[t]
    \centering
    \includegraphics[width=\linewidth]{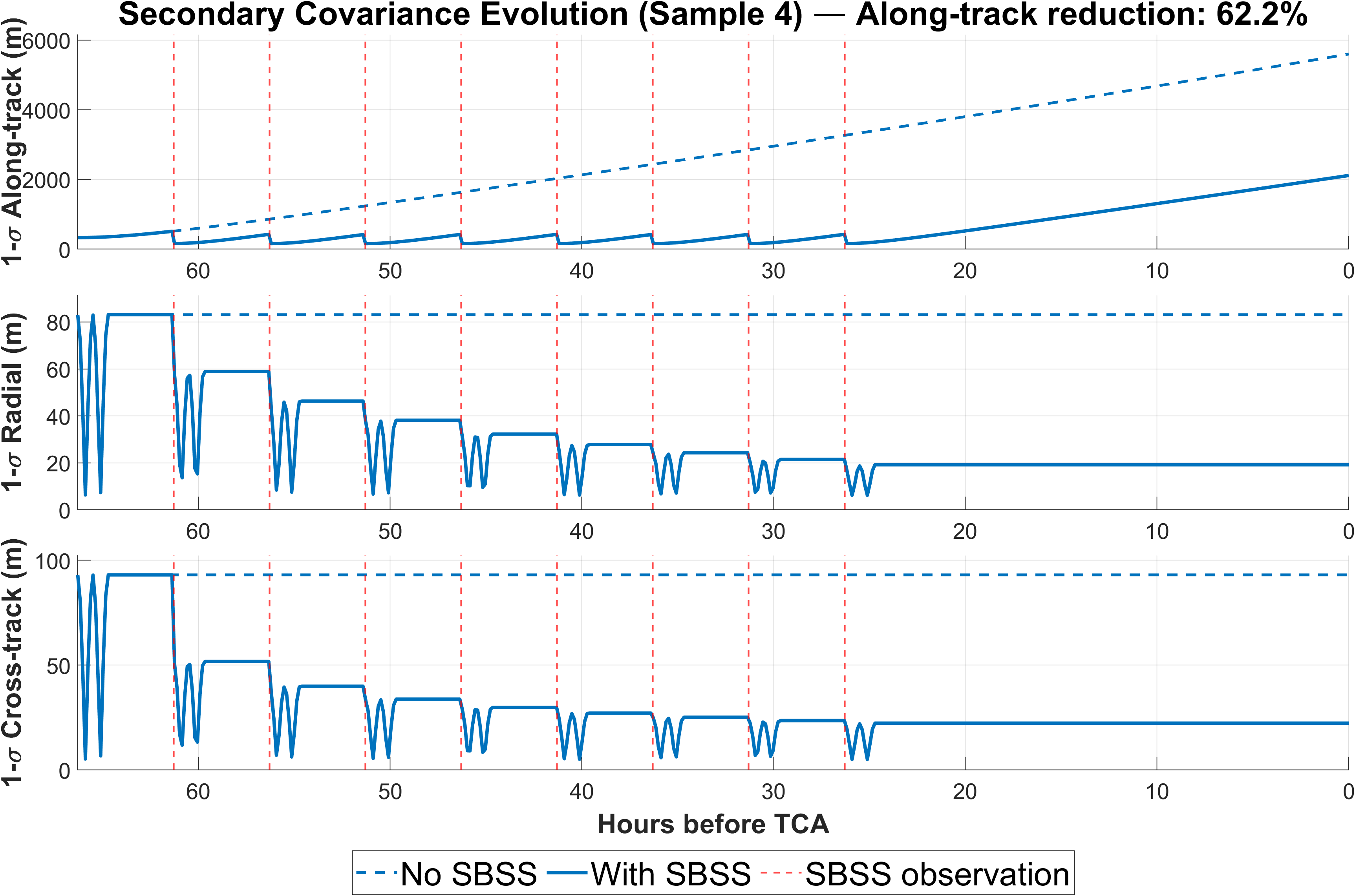}
    \caption{Representative conjunction covariance evolution with and without
    SBSS updates. The along-track uncertainty is reduced by 62.2\% in the
    example.}
    \label{fig:sbss_collision}
\end{figure}

Across all 730 cases, SBSS updates reduce the along-track uncertainty, the component that grows most between measurements, by a median of 61.8\%. Figure~\ref{fig:sbss_collision} shows a representative covariance evolution in which the along-track reduction of 62.2\% is close to that median, demonstrating how this reduction arises. Each update contracts the propagated covariance before the uncertainty grows again, with the largest reduction in the along-track component. In turn, fewer cases exceed the adopted $P_c$ decision threshold of $1\times10^{-5}$: 74.4\% with SBSS updates, compared with 98.6\% without them. Under the assumed SBSS state uncertainties, additional space-based
observations can therefore materially change the uncertainty entering conjunction assessment and the resulting collision-risk decisions.

\subsubsection{Orbit knowledge during ground-tracking disruption} \label{sec:sbss_comms} 
\begin{figure}[t]
    \centering
    \includegraphics[width=\linewidth]{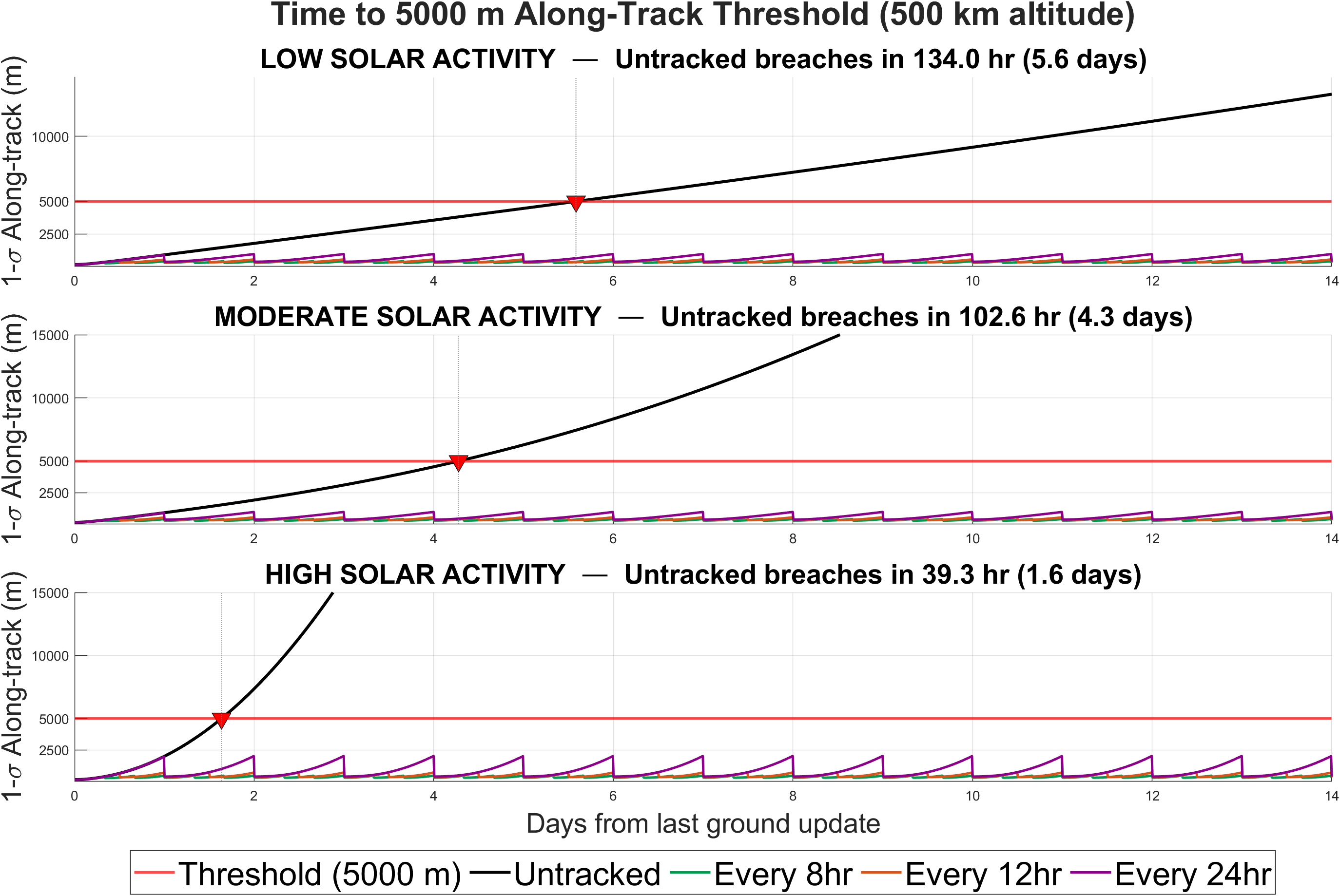}
    \caption{Along-track uncertainty following loss of ground-based tracking.
    Periodic SBSS updates bound covariance growth below the adopted 5\,km
    threshold for the simulated cases.}
    \label{fig:sbss_comms}
\end{figure}

Figure~\ref{fig:sbss_comms} shows the propagated along-track covariance for a satellite at 500\,km altitude under low, moderate, and high solar activity for four different tracking scenarios. A 5\,km $1\sigma$ along-track uncertainty is adopted as a representative orbit-knowledge threshold for S- and X-band communication operations. Without subsequent observations in the event of ground radar disruption, the 5\,km threshold is reached sooner as solar activity rises, after approximately 134.0, 102.6, and 39.3\,h (5.6, 4.3, and 1.6\,days), respectively. The faster degradation under high solar activity reflects the strong sensitivity to atmospheric-drag uncertainty. 

As shown in Figure~\ref{fig:sbss_comms}, the potential value of SBSS observations in maintaining orbit knowledge during temporary ground-tracking outages is assessed using update intervals of 8, 12, and 24\,h. These intervals exceed the 7\,h re-observation cadence sustained by the 80-satellite constellation for nearly every detected RSO (\ssec{sec:cadence}). Periodic covariance updates were applied with SBSS $1\sigma$ state uncertainties of 50--100\,m radial, 300--500\,m along-track, and 50--100\,m cross-track. The state uncertainty is derived from our ongoing parallel work, which is not presented in this paper. For the cases considered, subsequent SBSS observations bound this degradation in a cyclic pattern of contraction and growth, keeping the along-track uncertainty well below the 5\,km threshold throughout the simulated disruption, including under high solar activity. Overall, if each re-observation yields a state update of the assumed accuracy, SBSS observations provide an independent means of bounding orbit-knowledge degradation when ground-based tracking is unavailable.

\begin{table*}[!t]
\centering
\footnotesize
\caption{Summary of findings by contribution for the mixed
near-equatorial/SSO architecture, with their design implications.}
\label{tab:findings}
\renewcommand{\arraystretch}{1.3}

\begin{tabular}{|>{\raggedright\arraybackslash}p{0.14\textwidth}
|>{\raggedright\arraybackslash}p{0.47\textwidth}
|>{\raggedright\arraybackslash}p{0.31\textwidth}|}
\hline
\hd{Contribution} & \hd{Finding} & \hd{Design implication} \\
\hline\hline

1. Multi-observer simulation framework
&
\ssec{sec:quality}. Median line-of-sight residual of 1.94\,arcsec
(0.036\,px); median boresight error of 1.22\,arcsec over the 91.7\% of
frames with a verified attitude.
&
RSO measurements are obtained only after attitude verification, preserving
the primary attitude-determination function.
\\
\hline

2. Constellation-level assessment
&
\ssec{sec:sizing}. Of the 10{,}592 simulated RSOs, 9{,}509 (89.8\%) are
geometrically observable with the adopted architecture, and 16 mixed
observers reach 9{,}501.
&
Sixteen mixed observers approach the geometric coverage ceiling. Extending
coverage to the remaining lower-altitude population requires
below-horizontal viewing or lower observer orbits.
\\
\cline{2-3}

&
\ssec{sec:cadence}. The fraction of detected RSOs satisfying the 7\,h cadence
criterion increases from 56.9\% at 16 satellites to 98.9\% at 80.
&
Beyond the coverage operating point, additional observers primarily improve
re-observation cadence rather than unique-object coverage.
\\
\cline{2-3}

&
\ssec{sec:sync}. Triple co-detection first appears at approximately
24 satellites. At 40 satellites, the mixed configuration provides 399 triple
co-detections, compared with 63 for SSO and none for the near-equatorial
configuration.
&
Mixed orbital planes increase simultaneous multi-observer opportunities when
spatially separated lines of sight are required.
\\
\hline

3. Observability assessment
&
\ssec{sec:magnitude}. At $V\leq6$, 99.6\% of 3\,m and 17.8\% of 50\,cm
objects are recovered. Achieving 90\% completeness requires $V=8.25$ at
50\,cm, $V=11.75$ at 10\,cm, and $V=16.75$ at 1\,cm.
&
Dual-purpose star trackers support meter-class surveillance, while
near-complete detection of smaller targets requires deeper staring imagers
for the decimeter class and tracking telescopes for the centimeter class.
\\
\cline{2-3}

&
\ssec{sec:planes}. Near the sensor sensitivity limit, the near-equatorial
configuration detects 14--23 times more 1--10\,cm objects and provides
longer observation arcs, whereas the SSO configuration provides slightly
greater geometric coverage and 39\% more passes per object.
&
Near-equatorial geometry favors detection of smaller and fainter targets near
the sensor limit, whereas the SSO geometry becomes more beneficial when
sensor sensitivity is sufficient for high completeness.
\\
\hline

4. Operational assessment
&
\ssec{sec:operational}. Representative SBSS updates reduce along-track
uncertainty by a median of 61.8\% across 730 conjunction cases and keep it
below 5\,km during the simulated ground-tracking disruptions with 8--24\,h
update intervals.
&
Under the assumed SBSS state uncertainties, periodic observations have
potential value for conjunction assessment and continuity of orbit knowledge.
\\
\hline

\end{tabular}
\end{table*}


\subsection{Summary of findings}
\label{sec:summary}

The findings reveal three coupled design considerations for an untasked SBSS
architecture: constellation size, sensor sensitivity, and observing geometry
(Table~\ref{tab:findings}). Once unique-object coverage approaches its
geometric ceiling, additional observers primarily improve re-observation
cadence and simultaneous viewing. Sensor sensitivity then determines the
smallest RSO size that can be detected with the required completeness, while
the observer orbital plane determines the range, illumination, and dwell
conditions under which those detections occur. These factors should therefore
be considered jointly when selecting the constellation and optical payload.
The operational assessment further indicates the potential value of the
resulting observations for maintaining orbit knowledge under the assumed
SBSS state uncertainties.


\subsection{Scope and limitations}
\label{sec:limitations}

The results should be interpreted within the modeling assumptions and simulation
scope adopted in this study. Four considerations are particularly relevant to
their generalization beyond the simulated cases.

\begin{itemize}\itemsep2pt

\item \textbf{RSO photometry.}
RSOs are modeled as spheres with common
albedo and diffuse--specular mixing parameters
to isolate the effects of target size and
observation geometry. In practice, these
properties vary with surface materials,
shape, and
attitude~\cite{fankhauser2023satellite,romero2026oneweb}.
The reported magnitude and size-completeness
results therefore represent the adopted
nominal photometric scenario rather than
object-specific predictions.

\item \textbf{Sensor and detection model.}
The simulated star tracker uses representative CMOS noise parameters and a
uniform background rather than flight-characterized imagery. Directional
background sources, including Earth albedo and lunar and zodiacal light, are
not modeled explicitly. Consequently, the SDP detection depth depends on the
assumed sensor and background conditions. The conservative $V=6$ analysis
threshold reduces this dependence when evaluating the principal
constellation and completeness results.

\item \textbf{Catalog and simulation scope.}
The simulated catalog contains 10{,}592 Starlink trajectories over a single
24\,h epoch. It provides a large LEO population for evaluating the proposed
architecture, but does not include debris, rocket bodies, or spacecraft from
other operators. Seasonal changes in illumination geometry and run-to-run
noise variation are also outside the present simulation. The reported coverage, cadence, and detectability
results are therefore specific to the simulated
population and epoch, while further optimization
of orbital planes and observer allocations
requires mission-specific evaluation.

\item \textbf{Operational assessment.}
The covariance studies use representative SBSS state uncertainties rather
than uncertainties obtained through orbit determination from the simulated
angular measurements. They therefore quantify the potential value of
periodic updates at the assumed accuracy. Deriving these state uncertainties
directly from MOST measurements is reserved for future work.

\end{itemize}

The orbital-plane results correspond to the simulated epoch and SSO orbit
near 14:45 LTAN. Other epochs and SSO local times may alter the illumination
and phase-angle conditions, while the range differences remain governed by
the relative orbital geometry.

\section{Conclusions}
\label{sec:conclusions}

This study evaluated the feasibility of using distributed, untasked
dual-purpose star trackers for space-based RSO surveillance. The MOST
framework combines multi-observer orbital geometry, RSO photometry, synthetic
star-tracker imagery, and a single detection pipeline for attitude
determination and RSO tracking. By separating geometric, photometric, and
SDP-detection performance, the analysis identifies how constellation
geometry, sensor sensitivity, and image processing affect surveillance
performance.

At the constellation level, 16 three-head observers reach 9{,}501 of the
9{,}509 geometrically accessible RSOs within 24\,h, establishing the
operating point for unique-object coverage. Adding observers beyond this
point yields little additional coverage but continues to improve
re-observation cadence. These repeated passes provide additional angular
measurements that can support subsequent orbit determination and refinement.
Larger constellations also increase simultaneous multi-observer detections,
providing spatially separated lines of sight to the same RSO. These lines of
sight enable triangulation and yield range information that is unavailable from a single
angles-only observation. The mixed near-equatorial/SSO
configuration provides the strongest triple co-detection performance among
the configurations studied. Thus, once near-complete geometric coverage is achieved, additional observers
primarily increase the availability of repeated measurements and
multi-observer geometry.

Sensor sensitivity determines the target sizes for which this geometric
access can be converted into detections. At the adopted $V=6$ threshold,
99.6\% of sunlit, in-FOV 3\,m RSOs satisfy the photometric criterion,
supporting near-complete detection of Starlink-class targets. Progressively
smaller objects require substantially greater sensitivity. Achieving 90\%
completeness requires limiting magnitudes of $V=8.25$ at 50\,cm,
$V=11.75$ at 10\,cm, and $V=16.75$ at 1\,cm. The flight-sensor comparison
therefore indicates a progression from dual-purpose star trackers for
meter-class surveillance, to deeper staring imagers for the decimeter class,
and dedicated tracking telescopes for routine centimeter-class surveillance.

The effectiveness of a given sensor sensitivity also depends on observer
orbital geometry. Near the sensor limiting magnitude, the shorter ranges and
more favorable illumination of the near-equatorial configuration increase
the detection of faint RSOs. Its lower relative motion with the predominantly
prograde RSO population also provides longer continuous observation arcs.
When the sensor is sufficiently
sensitive to achieve high completeness for the target size, these
photometric advantages become less important. The slightly greater geometric
coverage and higher pass frequency of the SSO configuration then become more
relevant. Orbital-plane selection should therefore be considered together
with target size, sensor sensitivity, and the required observation geometry.

Overall, the MOST framework demonstrates how constellation geometry and optical-sensor
capability can be evaluated jointly for untasked space-based surveillance.
The covariance studies further indicate that, under the assumed state-update
accuracies, periodic SBSS-derived updates can help maintain orbit knowledge
during gaps in ground-based tracking. Together, these results provide a
quantitative basis for designing distributed SBSS architectures according to
the target population and surveillance objective.

\subsection{Future work}

Future work will extend the MOST framework in three directions.

\begin{enumerate}[label=\arabic*., leftmargin=*, align=left]

\item \textbf{Image stacking and improved detection algorithms} will be
investigated to increase the effective sensitivity of star-tracker-class
sensors and extend detection toward fainter RSOs.

\item \textbf{Dedicated tracking sensors} will be incorporated to evaluate
centimeter-class surveillance using longer integrations and active target
tracking.

\item \textbf{Orbit determination} will be performed directly from the
simulated angular measurements, allowing the achievable state accuracy and the
operational value of subsequent SBSS updates to be evaluated end-to-end.

\end{enumerate}




\appendix{: Supplementary Information}

\subsection{Notation and acronyms}

The principal symbols used in the photometric and sensor models are as
follows. Target properties are denoted by RSO diameter $d$, cross-sectional
area $A=\pi(d/2)^2$, albedo $\rho$, solar phase angle $\alpha$, and
diffuse--specular mixing coefficient $\beta$. The corresponding diffuse and
specular weights are $B_\mathrm{diff}$ and $B_\mathrm{spec}$, with phase
terms $F_\mathrm{diff}$ and $F_\mathrm{spec}$. Their combination $\rho_{AF}$
denotes the effective reflecting cross-section. Geometric quantities are the
observer--RSO slant range $r$, Sun--object distance $d_\odot$, and one
astronomical unit $a$.

Photometric and detector quantities are the apparent visual magnitude $V$,
solar apparent visual magnitude $V_\odot$, V-band zero-point photon
irradiance $E_0$, quantum efficiency $\eta$, optical transmittance $\tau$,
aperture area $A_\mathrm{app}$, detector signal $S_{e^-}$, and integration
time $t_\mathrm{int}$. The apparent angular rate is $\dot{\theta}$, giving a
trail length $L=\dot{\theta}t_\mathrm{int}$. The remaining quantity is the probability of
collision $P_c$. Symbols specific to Algorithm~\ref{alg:pipeline} are defined
therein.

Principal acronyms are ADC (analog-to-digital converter), ADU
(analog-to-digital unit), APS (active-pixel sensor), CMOS
(complementary metal-oxide-semiconductor), COTS (commercial off-the-shelf),
FOV (field of view), LEO (low Earth orbit), LTAN (local time of ascending
node), LVLH (local vertical local horizontal), QUEST (quaternion estimator), RMS (root mean square), RSO
(resident space object), SBSS (space-based surveillance system), SGP4
(Simplified General Perturbations 4), SNR (signal-to-noise ratio), SSO
(sun-synchronous orbit), TCA (time of closest approach), and TLE (two-line
element set).

\subsection{Reproducibility notes}

The simulator was implemented in MATLAB R2024b using the Aerospace and Image
Processing Toolboxes, with Python, NumPy, pandas, and Matplotlib used for
post-processing. The RSO population is drawn from the CelesTrak Starlink
catalog captured on 18 June 2026 (UTC), containing 10{,}592 TLEs. The
near-equatorial and SSO observer rings are seeded from the LUMELITE-4
(NORAD 56309) and TRANSPORTER-16 OBJECT A (NORAD 68416) element sets,
respectively. Stellar data are obtained from the Hipparcos catalog
(ESA/CDS Strasbourg).

All simulation runs begin at 2026-06-18 00:00:00 UTC (JD 2461209.5) and span
24\,h with a 5\,s sampling interval, giving 17{,}281 samples per sensor
feed. Random seed 7 is used for sensor-noise generation. The 80-satellite
configuration contains 40 near-equatorial and 40 SSO observers, each carrying
three LVLH-fixed optical heads oriented at $0^\circ$, $45^\circ$, and
$135^\circ$ from ram. Smaller constellation cases use uniformly spaced
subsets of these two rings.

Sensor parameters are listed in Table~\ref{tab:sensor}. Geometric metrics are
computed directly from the propagated observer--RSO geometry, photometric
completeness from the apparent visual magnitude model in Eq.~\ref{eq:vmag}, and
detection metrics from SDP-confirmed tracks.

\subsection{Supplementary photometric results}
\label{app:photometric}

\begin{figure}[!t]
\centering
\includegraphics[width=\columnwidth]{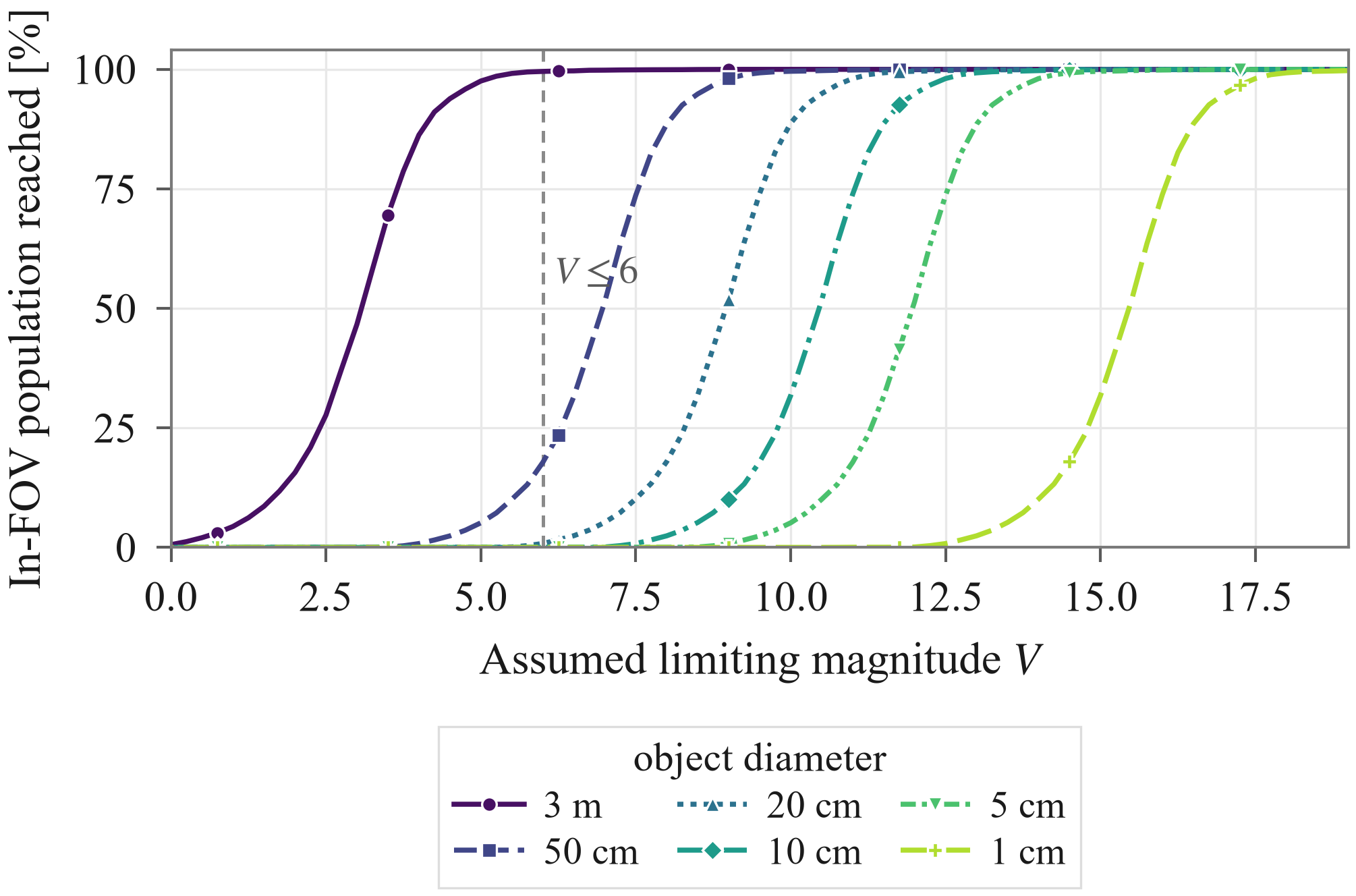}
\caption{Photometric completeness versus sensor limiting magnitude for six
RSO sizes in the 16-satellite mixed configuration. The dashed line marks the
conservative $V=6$ analysis threshold.}
\label{fig:completenessmixed}
\end{figure}

Figure~\ref{fig:completenessmixed} provides the continuous size--sensitivity
relationship underlying the discrete values reported in
Table~\ref{tab:sizes}. Completeness is evaluated over the 9{,}484 sunlit,
in-FOV RSOs of the 16-satellite mixed configuration for which apparent visual
magnitude is defined. For each target size, increasing the assumed limiting
magnitude progressively recovers fainter objects until the curve approaches
its geometric completeness ceiling.

\section*{Acknowledgments}
\addcontentsline{toc}{section}{Acknowledgments}
This research is supported by the Ministry of Education, Singapore under
its Academic Research Fund Tier 1 (FY2025). 

Star data are from the Hipparcos catalog (ESA / CDS Strasbourg). Two-line element sets
were obtained from CelesTrak.

The authors used ChatGPT and Claude, developed by OpenAI and Anthropic, for grammar checking, language polishing, 
and improving the clarity of the manuscript. The technical content, analysis, results, and conclusions were developed 
and verified by the authors.

\bibliographystyle{IEEEtran}
\bibliography{references}

\thebiography

\begin{biographywithpic}
{Sithija Ranaraja}{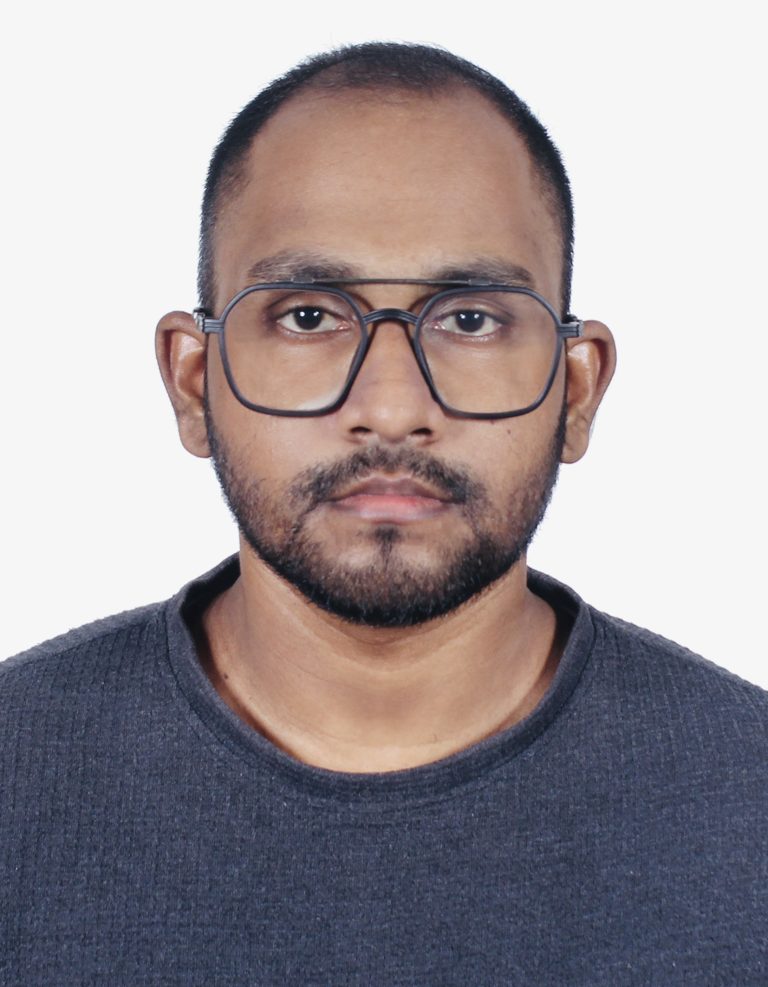}
\textit{received his B.Sc. (Hons.) degree in Electronic and Telecommunication
Engineering from the University of Moratuwa, Sri Lanka, in 2025. He is
currently pursuing a Ph.D. in Electrical and Computer Engineering at the
National University of Singapore (NUS), with a focus on robotics, control, and
intelligent systems. He conducts his research at the Satellite Technology and
Research Centre (STAR), a joint laboratory between NUS and DSO National
Laboratories. His current research focuses on space-based space surveillance
and space situational awareness.}
\end{biographywithpic}

\begin{biographywithpic}
{Sean Keyuan Yeo}{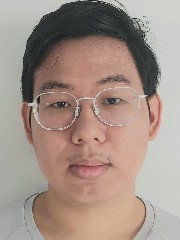}
\textit{received his Bachelor of Engineering in Mechanical Engineering from the National University of Singapore (NUS) in 2021. Since then, he has been a Research Engineer at the Satellite Technology and Research Centre (STAR), a joint laboratory between NUS and DSO National Laboratories. His research interests include astrodynamics, collision risk assessment and space situational awareness.}
\end{biographywithpic}

\begin{biographywithpic}
{Ankit Srivastava}{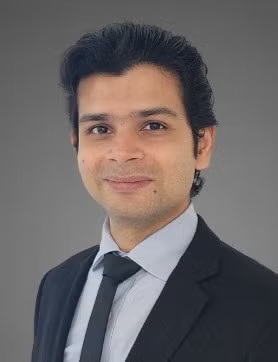}
\textit{is an Assistant Professor within the Department of Electrical and Computer Engineering (ECE) under the College of Design and Engineering (CDE) at National University of Singapore (NUS). He is also Program Director and one of the founding members of the Satellite Technology and Research Centre, a joint laboratory between NUS and DSO National Laboratories. Before assuming his current role, he served as a Research Fellow at STAR and Research Associate at the Satellite Research Centre (SaRC) at Nanyang Technological University (NTU). Specializing in embedded software design and development for small satellites, Ankit has played a pivotal role in the successful launches of Velox-C1, Velox-II, and Lumelite-4 satellites. In addition to his contributions to the satellite technology, he has been actively involved in mentoring and supervising students at both NUS and NTU. Ankit received Master of Science in Embedded Systems from the School of Computer Engineering (SCE) at NTU and Bachelor of Technology in Electronics and Communications Engineering from National Institute of Technology-Calicut. His areas of interest encompass Distributed Computing and Embedded Systems in Space Technology.}
\end{biographywithpic}

\begin{biographywithpic}
{Shu Ting Goh}{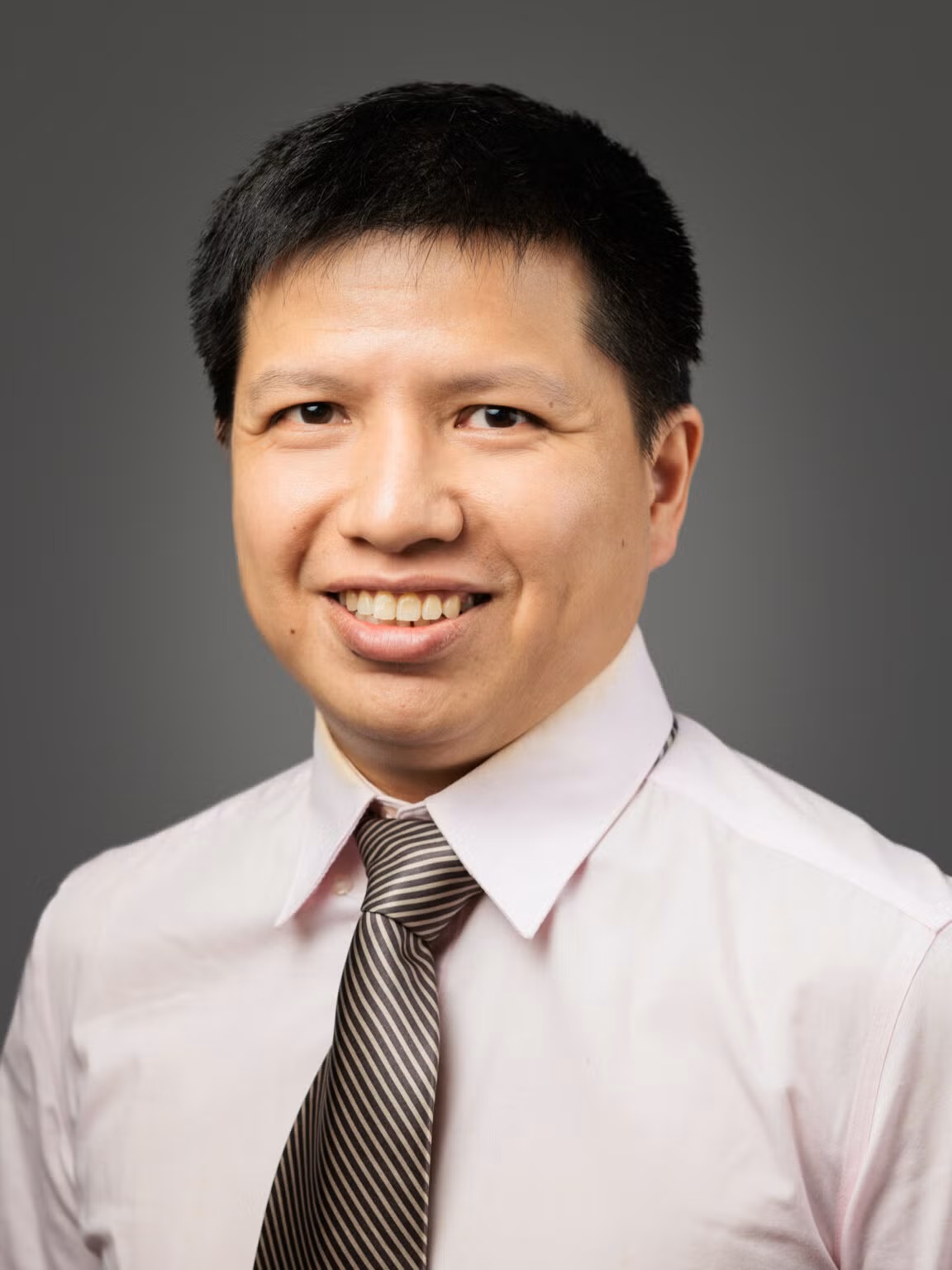}
\textit{joined the Department of Electrical and Computer Engineering as Lecturer in October 2022. Previously, he was a research fellow in Satellite Technology and Research Centre.  Dr Goh received his Ph.D. degree at the Mechanical Engineering–Engineering Mechanics Department, Michigan Technological University in 2012. He joined the Satellite Technology and Research Centre, NUS as Research Fellow since 2017. He was the satellite mission designer and analyst for Lumelite satellite programs in STAR Centre. Before joining NUS, he was a Research Fellow in the Satellite Research Centre, Nanyang Technological University. His research interests include the formation flying navigation and control, attitude determination, estimation algorithms, and space-based solar power system design and applications. He had published more than 18 peer reviewed publications in journals. He also received the best paper award from IEEE WiSEE conference in 2021. Currently, he is a member of AIAA Small Satellite Technical Committee.}
\end{biographywithpic}

\begin{biographywithpic}
{Bharadwaj Veeravalli}{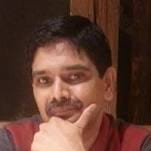}
\textit{(Senior Member, IEEE \& IEEE-CS), received the BSc degree in physics, from Madurai-Kamaraj University, India, in 1987, the Master’s degree in Electrical Communication Engineering from the Indian Institute of Science(IISc), Bangalore, India in 1991, and the PhD degree from the Department of Aerospace Engineering, Indian Institute of Science, Bangalore, India, in 1994. He received gold medals for his bachelor degree overall performance and for an outstanding PhD thesis (IISc, Bangalore India) in the years 1987 and 1994, respectively. He is currently with the Department of Electrical and Computer Engineering, Communications and Information Engineering (CIE) division, at The National University of Singapore, Singapore, as a tenured Associate Professor. His main stream research interests include, Cloud/grid/cluster computing (big data processing, analytics and resource allocation), Scheduling in Parallel and Distributed systems including, Distributed Satellite Systems (AI-enabled Edge computing and resource allocation) , Cybersecurity (Fully-homomorphic Encryption(FHE), intrusion detection, data storage, image-based steganography), and designing ML\&DL solutions for Computer Vision \& Image Processing application problems. He is one of the earliest researchers in the field of Divisible Load Theory (DLT). He has served in several  editorial boards of journals including, IEEE Transactions on Parallel \& Distributed Systems, IEEE TC, IEEE-TSMC, IEEE Transactions on Cloud Computing, etc., as an Associate Editor. He is a senior member of the IEEE and the IEEE-CS.}
\end{biographywithpic}

\begin{biographywithpic}
{Sheral Crescent Tissera}{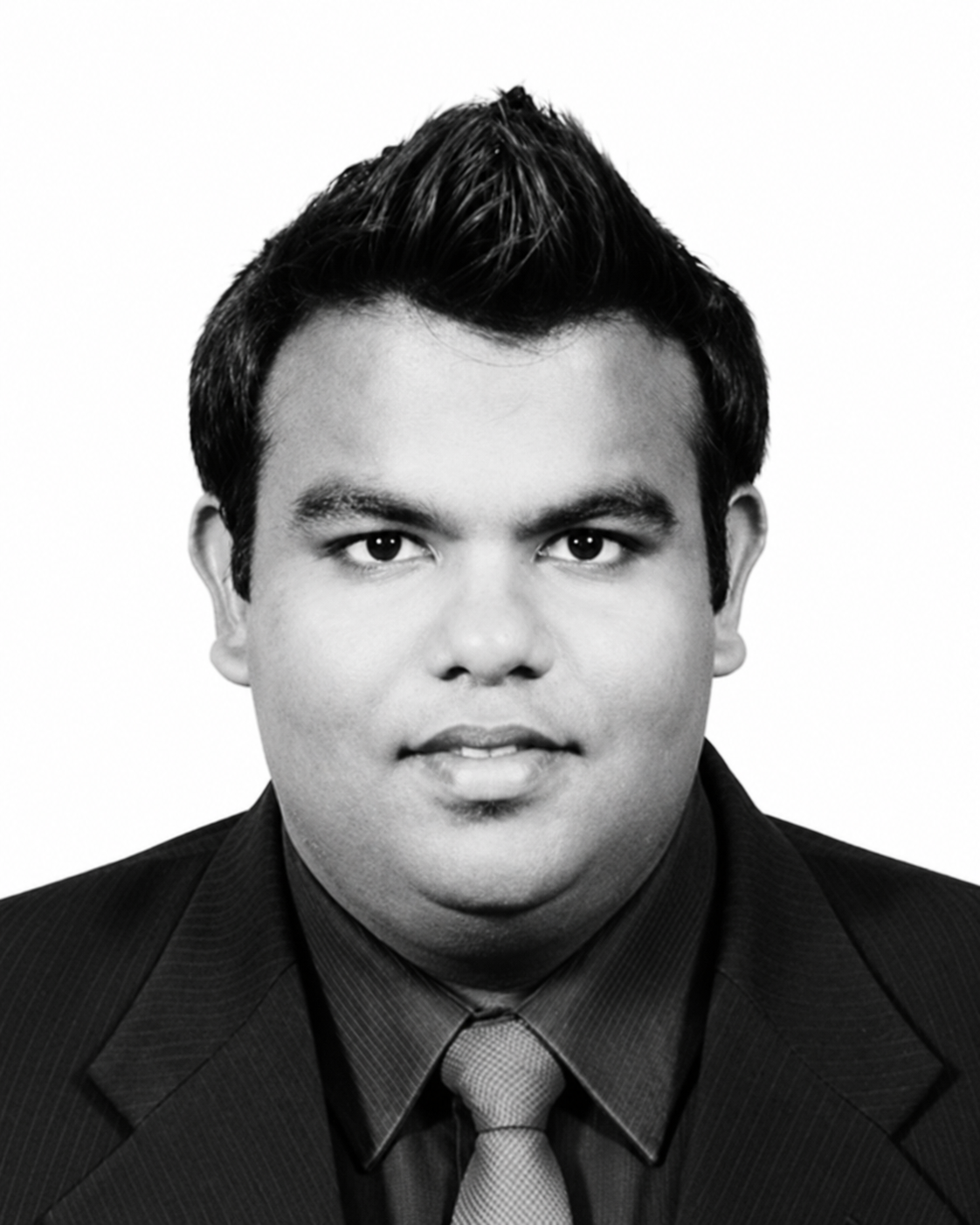}
\textit{is an Assistant Professor in the Department of Electrical and Computer Engineering, National University of Singapore (NUS), with a Courtesy Joint Appointment in the Department of Mechanical Engineering. He is a founding member of the Satellite Technology and Research Centre (STAR), a joint laboratory between NUS and DSO National Laboratories, and currently serves as its Deputy Director. Prior to joining NUS, he was a Research Engineer at the Satellite Research Centre (SaRC), Nanyang Technological University (NTU), Singapore, from 2013 to 2017. He received his B.Eng. in Aerospace Engineering and M.Eng. in Electrical and Electronic Engineering from NTU in 2013 and 2017, respectively, and earned his Ph.D. in Electrical and Computer Engineering from NUS in 2023, focusing on satellite attitude determination and control. His research centers on guidance, navigation, and control (GNC) for space autonomy, with particular emphasis on spacecraft attitude determination and control, space-based surveillance for space situational awareness, and collision avoidance. He also maintains complementary research interests in small satellite systems, space robotics, space mechanisms, edge computing, and GNC verification and experimentation through hardware-in-the-loop testing.}
\end{biographywithpic}

\end{document}